\documentclass[a4paper]{article}
\usepackage[dvips]{graphics,graphicx}
\usepackage{hyperref}
\usepackage{amsfonts,amssymb,amsmath,color,mathrsfs, amstext, bm}
\usepackage{amsbsy, amsopn, amscd, amsxtra, amsthm,authblk}
\usepackage{mathtools}
\usepackage{color}
\usepackage{svg}
\usepackage{appendix}
\usepackage{geometry}
\newtheorem{proposition}{Proposition}

\allowdisplaybreaks

\def\cL{\mathcal{L}}

\def\cQ{\mathcal{Q}}

\def\cA{\mathcal{A}}

\def\cH{\mathcal{H}}

\def\qnew{q^{\text{new}}}
\def\pnew{p^{\text{new}}}

\numberwithin{equation}{section}
\numberwithin{figure}{section}
\numberwithin{table}{section}

\title{Some transdimensional Langevin dynamics for grand canonical ensemble}

\author[a,b]{Lei Li\thanks{E-mail: leili2010@sjtu.edu.cn}}
\author[c]{Jian-Guo Liu\thanks{E-mail: jliu@math.duke.edu}}
\author[a]{Xiangxian Luo\thanks{E-mail: xiangxianluo@sjtu.edu.cn} }
\affil[a]{School of Mathematical Sciences, Shanghai Jiao Tong University, Shanghai, 200240, P.R.China.}
\affil[b]{Institute of Natural Sciences, MOE-LSC, Shanghai Jiao Tong University, Shanghai, 200240, P.R.China.}
\affil[c]{Department of Mathematics, Department of Physics, Duke University, Durham, NC 27708, USA}
\date{}

\begin{document}
\maketitle
\begin{abstract}
    We propose two transdimensional Langevin dynamics for the grand canonical ensemble. The first combines underdamped Langevin dynamics within each particle-number sector with insertion and deletion, mediated by standard Poisson jumps. Adopting the idea  in the generalized discontinuous Hamiltonian Monte Carlo approach, the second encodes the particle number as a  continuous auxiliary coordinate to mediate the change of particle sectors. Compared to the continuous fractional component Monte Carlo
(CFCMC) in literature, both proposed dynamics admit the grand canonical ensemble as the exact invariant measure with no bias. 
    We derive the sector-wise Fokker--Planck equations and verify invariance of extended measures with the prescribed grand canonical configuration marginal. While  proposed for grand canonical ensemble, our approaches can naturally be applied for other distributions with transdimensional parameters. Numerical experiments on a Gaussian model and a Lennard--Jones fluid show agreement with reference equilibrium statistics. Both samplers achieve higher effective sample sizes per unit time than a classcial Metropolis--Hastings baseline.
\end{abstract}
\section{Introduction}
Sampling equilibrium distributions is a central task in molecular simulation
and statistical mechanics \cite{frenkel2002understanding,tuckerman2023statistical}.
For systems with a fixed number of particles, underdamped Langevin dynamics
provides a standard sampling mechanism: it evolves on a fixed-dimensional
phase space and preserves the canonical distribution under suitable
conditions \cite{leimkuhler2015molecular}. Many systems of physical interest,
however, exchange both energy and particles with a reservoir. Their equilibrium
distribution is then the grand canonical ensemble, which is supported on a
disjoint union of configuration spaces of different dimensions.

In the grand canonical ensemble, the temperature \(T\), volume \(V\),
and chemical potential \(\mu\) are fixed. The energy and particle number
fluctuate through exchange with the reservoir
\cite{frenkel2002understanding,tuckerman2023statistical}.
Let \(\beta=(k_B T)^{-1}\) be the inverse temperature and \(Q_N(T,V)\)
the canonical configurational partition function for \(N\) particles with
potential energy \(U_N\). The factor \(1/N!\) for indistinguishability is
included in \(Q_N\). We absorb the momentum contribution into the activity
and write \(z=e^{\beta\mu}\). The probability of finding \(N\) particles is
\[
  \mathbb P(N)=\frac{z^N Q_N(T,V)}{\Xi(T,V,\mu)},
  \qquad
  \Xi(T,V,\mu)=\sum_{N=0}^{\infty}z^N Q_N(T,V).
\]
Changing \(\mu\) changes the relative probabilities of different particle
numbers. Derivatives of \(\log\Xi\) give the mean particle number and its
dependence on the chemical potential,
\[
  \langle N\rangle=\beta^{-1}\partial_\mu\log\Xi,
  \qquad
  \left(\frac{\partial\langle N\rangle}{\partial\mu}\right)_{T,V}
  =\beta\bigl(\langle N^2\rangle-\langle N\rangle^2\bigr).
\]
The grand canonical ensemble is widely used to study adsorption in porous
materials. The adsorbed particles exchange with a reservoir, so their number
varies with the reservoir chemical potential. Grand canonical simulations
have been used to calculate adsorption isotherms of chain molecules in
zeolites \cite{smit1995gcmc} and to study density profiles and solvation forces of dense fluids \cite{snook1980solvation}. The density and energy distributions
obtained from these simulations are also used to study liquid--vapour
coexistence and critical behaviour \cite{wilding1995critical}.
Such calculations require accurate sampling of both the particle number and
the configurations at each fixed particle number.

Classical grand canonical Monte Carlo (GCMC) combines configurational
moves with particle insertion and deletion. Trial moves are accepted
according to the Metropolis
rule \cite{metropolis1953equation,adams1975grand}.
Consider uniform insertion in the volume and uniform selection of a
particle for deletion. If insertion and deletion are attempted with equal
probabilities, the insertion acceptance probability is
\cite{allen2017computer}
\[
  \alpha_{\mathrm{ins}}
  =\min\left\{1,\frac{zV}{N+1}e^{-\beta\Delta U}\right\},
  \qquad
  \Delta U=U_{N+1}(q^N,q_{\mathrm{new}})-U_N(q^N).
\]
In dense fluids, direct insertion often causes strong overlaps with
neighbouring particles. The resulting energy increase makes acceptance
unlikely. Configurational-bias methods improve insertion proposals,
particularly for molecules with internal structure \cite{smit1995gcmc}.
Langevin dynamics uses forces and thermal noise to sample configurations.
For a fixed particle number \(N\), underdamped Langevin dynamics evolves
positions and momenta according to
\cite{leimkuhler2015molecular}
\[
  dq_t^N=\frac{p_t^N}{m}\,dt,
  \qquad
  dp_t^N=-\nabla U_N(q_t^N)\,dt
  -\gamma\frac{p_t^N}{m}\,dt
  +\sqrt{\frac{2\gamma}{\beta}}\,dW_t^N,
\]
where \(m>0\) is the particle mass, \(\gamma>0\) is the friction parameter,
and \(W_t^N\) is a standard Brownian motion in the momentum space.
The friction and noise satisfy the fluctuation--dissipation relation, so
the dynamics preserves the canonical measure within each sector and
the particle number remains fixed. 
Grand canonical sampling, howerver, requires
transitions between different particle-number sectors through insertion and
deletion moves. One way to generate these moves is nonequilibrium candidate
Monte Carlo, which uses finite-time switching protocols with an acceptance
correction \cite{nilmeier2011nonequilibrium}. During switching, Langevin
propagation allows the surrounding particles to relax as a particle is
coupled or decoupled \cite{melling2023enhanced}.
Continuous fractional component Monte Carlo (CFCMC) also uses gradual
coupling to facilitate particle exchange \cite{shi2007cfc}.
It introduces a fractional particle in an expanded ensemble. A parameter \(\lambda\in[0,1]\) controls
its interactions with the whole particles. The fractional particle is
decoupled at \(\lambda=0\) and fully interacting at \(\lambda=1\).
An adaptive bias helps the sampler explore the coupling range.
Integrating over all values of \(\lambda\) generally gives a configuration
marginal different from the physical grand canonical distribution.
Physical observables must then be evaluated with estimators that account
for the auxiliary coupling and bias. We previously developed generalized discontinuous Hamiltonian Monte Carlo (GDHMC), which uses a continuous auxiliary coordinate to connect state spaces of different dimensions \cite{li2026generalized}. Its interface rules include proposal-dependent energy corrections to satisfy detailed balance and form the basis of our auxiliary-variable-mediated Langevin dynamics.

In this work, we combine Langevin evolution with particle exchange to formulate two transdimensional Langevin
dynamics for the grand canonical ensemble. The first is a jump-mediated
process: underdamped Langevin dynamics is used within each particle-number
sector, while Poisson clocks trigger insertion and deletion proposals
subject to Metropolis--Hastings acceptance.
The second is an
auxiliary-variable-mediated process. Building on GDHMC\cite{li2026generalized} and earlier discontinuous Hamiltonian sampling \cite{nishimura2020discontinuous}, we encode the \(N\)-particle sector by an
auxiliary interval \(I_N=[N,N+1)\). Langevin dynamics evolves within each
sector. At an integer interface, insertion or deletion occurs when the
auxiliary kinetic energy covers the proposal-corrected free-energy change;
otherwise, the auxiliary momentum is reflected.

We derive coupled sector-wise Fokker-Planck equations with jump or
interface terms and verify invariance of the extended target measures for
both continuous-time processes. Integrating out the momenta and, where
present, the auxiliary coordinate recovers the prescribed grand canonical
configurational distribution exactly. For the auxiliary-variable-mediated
process, the proof identifies the balance between interior probability flux
and interface transitions. The constructions also apply to other
sector-indexed targets with suitable reversible dimension-changing proposals.
Numerical experiments on a Gaussian model and a Lennard--Jones fluid
show agreement with analytical or reference equilibrium statistics. For the
pressure observable in the Lennard--Jones experiment, both samplers achieve
higher effective sample sizes per unit CPU time than a classical
Metropolis--Hastings baseline.

As a remark for related works, Langevin methods have also been developed for the isothermal--isobaric
(NPT) ensemble \cite{gao2016sampling,bernetti2020pressure}, where the simulation cell evolves along with the particles.
Liang et al.~\cite{liang2022random} derived such coupled equations and
combined them with random batch Ewald estimates of electrostatic forces
and pressure. Starting from these equations, Li and
Peng~\cite{li2025second} took the zero-mass limit of the cell dynamics to
obtain an overdamped equation for the volume. They proved that the resulting
system preserves the NPT measure and developed a second-order weak scheme
that maintains positive volume. These methods sample volume fluctuations
at fixed particle number. 

The remainder of the paper is organized as follows. Section~\ref{sec:targets}
introduces the grand canonical target and its extended state spaces and
measures. Section~\ref{sec:dynamics} defines the two transdimensional
Langevin processes. Section~\ref{sec:master-equations} derives their forward
equations and verifies invariance of the extended target measures.
Section~\ref{sec:numerics} presents numerical experiments.
 
\section{State Spaces and Target Measures}
\label{sec:targets}
\label{sec:opensys}
\label{sec:diff-process}

We consider a classical particle system at fixed temperature \(T\), volume
\(V\), and chemical potential \(\mu\). The system exchanges energy and
particles with a reservoir, so both its energy and particle number
fluctuate. Its grand canonical equilibrium distribution is therefore
supported on the disjoint union of configuration spaces for different
particle numbers. The decomposition
\[
  \pi_N(q^N)=w_N\,\pi(q^N\mid N),
  \qquad w_N=\mathbb P(N),
\]
separates the probability of each particle number from the conditional
distribution of particle configurations. Sampling must reproduce both factors,
through exploration within each sector and transitions between sectors.

To construct dynamics on this space, we first add particle momenta, which
allow configurations to evolve under Langevin dynamics. The second
construction also introduces a continuous variable $n$ for the particle number $N$ as an auxiliary coordinate to mediate particle
exchange. Let \(\pi'_N\) and \(\widehat\pi_N\) denote the two extended
target densities. They are chosen so that integrating out the additional
variables recovers \(\pi_N\), preserving both the conditional configuration
distribution and the sector weights. On each extended sector, their Gibbs
representations
\[
  \pi'_N=Z^{-1}e^{-\beta\mathcal H'_N},
  \qquad
  \widehat\pi_N=Z^{-1}e^{-\beta\mathcal H_N}
\]
define the corresponding Hamiltonians, with a normalization \(Z\) common
to all sectors. The Hamiltonians account for the statistical weights of
the sectors as well as their physical energies. Contributions that depend
on \(N\) must therefore be retained even when they are constant within a
sector.

On these extended spaces, we combine Langevin evolution at fixed particle
number with insertion and deletion between sectors. The first
process proposes exchanges at random times. The second attempts them when
the auxiliary coordinate reaches a sector boundary. In each case, the full
dynamics is designed to preserve the corresponding extended measure.
The state spaces and targets are defined in this section, and the
resulting dynamics are presented in Section~\ref{sec:dynamics}.

\subsection{The target grand canonical distribution}
\label{subsec:configuration-target}
We consider a classical particle system confined to a fixed domain \(\Omega \subset \mathbb{R}^d\). The system is coupled to an external reservoir, with which it may exchange both energy and particles. As a result, the particle number is not fixed.

For each \(N \geq 0\), let \(q^N=(q_1,\ldots,q_N)\in \Omega^N\) denote an \(N\)-particle configuration. The full particle configuration space is the disjoint union of all particle-number sectors,
\begin{equation}
  \Gamma = \bigsqcup_{N=0}^{\infty} \Omega^N,
\end{equation}
where $\bigsqcup$ represents the disjoint union. The sector \(N=0\) consists of a single point, which represents the vacuum
state. A probability density on \(\Gamma\) can therefore be represented as a
sequence of sector densities,
\begin{equation*}
  \pi = (\pi_0,\pi_1,\pi_2,\ldots),
\end{equation*}
where \(\pi_N\) is defined on \(\Omega^N\) and satisfies the normalization
condition
\begin{equation*}
  \sum_{N=0}^{\infty} \int_{\Omega^N} \pi_N(q^N)\,dq^N = 1 .
\end{equation*}

The equilibrium distribution of an open system at inverse temperature
\(\beta=(k_B T)^{-1}\) and chemical potential \(\mu\) is given by the grand
canonical ensemble. In its standard form, the probability density in the
\(N\)-particle
sector is
\begin{equation}
  \pi_N(q^N)
  =
  \frac{1}{\Xi}
  \frac{z^N}{N!}
  \exp\bigl(-\beta U_N(q^N)\bigr),
  \qquad
  z=e^{\beta\mu},
\end{equation}
where \(U_N\) is the potential energy of the \(N\)-particle configuration,
\(z\) is the activity, and \(\Xi\) is the grand canonical partition function,
\begin{equation*}
  \Xi
  =
  \sum_{N=0}^{\infty}
  \frac{z^N}{N!}
  \int_{\Omega^N}
  \exp\bigl(-\beta U_N(q^N)\bigr)\,dq^N .
\end{equation*}
Absorbing the chemical potential and combinatorial factors into an
effective potential gives
\begin{equation}
  \begin{aligned}
    \pi_N(q^N)&=Z^{-1}e^{-\beta\mathcal U_N(q^N)},\qquad Z=\Xi,\\
    \mathcal U_N(q^N)&=U_N(q^N)-\mu N+\beta^{-1}\log N! .
  \end{aligned}
\end{equation}
We write \(\pi(q)=Z^{-1}e^{-\beta\mathcal U(q)}\) on \(\Gamma\), with
\(\mathcal U(q)=\mathcal U_N(q^N)\) for \(q=q^N\in\Omega^N\).

\subsection{Momentum extension}
\label{subsec:momentum-extension}
We first add particle momenta to support Langevin dynamics within each
sector.

Let \(d_N=d\times N\) and \(p^N=(p_1,\ldots,p_N)\in\mathbb R^{d_N}\).
The phase space and kinetic energy are
\begin{equation}
  \Gamma'=\bigsqcup_{N=0}^{\infty}
  \left(\Omega^N\times\mathbb R^{d_N}\right),
  \qquad K_N(p^N)=\frac{|p^N|^2}{2m},\quad m>0.
\end{equation}
As in standard Hamiltonian and Langevin sampling
\cite{neal2011hamiltonian,leimkuhler2015molecular}, we introduce normalized
Gaussian momenta:
\begin{equation}
  \varphi_N(p^N)=Z_{p,N}^{-1}e^{-\beta K_N(p^N)},
  \qquad Z_{p,N}=\left(\frac{2\pi m}{\beta}\right)^{d_N/2}.
\end{equation}
The momenta are independent of the positions conditional on \(N\).
Their density is normalized separately in each sector, since the number
of momentum components changes with \(N\).
The extended target and its effective Hamiltonian are
\begin{equation}
  \label{eq:jump-dist}
  \begin{aligned}
    \pi'_N(q^N,p^N)
    &=\pi_N(q^N)\varphi_N(p^N)
    =Z^{-1}e^{-\beta\mathcal H'_N(q^N,p^N)},\\
    \mathcal H'_N(q^N,p^N)
    &=\mathcal U_N(q^N)+K_N(p^N)+\beta^{-1}\log Z_{p,N}.
  \end{aligned}
\end{equation}
For \(N=0\), the momentum space is a singleton and \(Z_{p,0}=1\).
The jump-mediated process will be defined on \(\Gamma'\) with target
\(\pi'=(\pi'_0,\pi'_1,\ldots)\).

\subsection{Auxiliary-variable extension}
\label{subsec:auxiliary-extension}

To formulate the auxiliary-variable-mediated process, we introduce an auxiliary variable \(n\in\mathbb R_+\) and momentum \(p_n\in\mathbb R\). The
\(N\)-particle sector is represented by the strip \(I_N=[N,N+1)\), which is the same as the continuous embeddings used in discontinuous Hamiltonian sampling
\cite{nishimura2020discontinuous,li2026generalized}. With
\(\chi_N=\mathbf1_{I_N}\), the extended state space is
\begin{equation}
  I_N=[N,N+1),\qquad \chi_N(n)=\mathbf1_{I_N}(n),
  \qquad
  \widehat\Gamma=\bigsqcup_{N=0}^{\infty}
  \left(I_N\times\mathbb R\times\Omega^N\times\mathbb R^{d_N}\right).
\end{equation}
A state in this strip is denoted by \(x^N=(n,p_n,q^N,p^N)\). Its physical
components remain in the \(N\)-particle phase space while \(n\) evolves in
the interior of \(I_N\); the integer endpoints serve as interfaces for
particle insertion and deletion.

Let \(K_{\mathrm{aux}}\) be an even kinetic energy satisfying
\begin{equation*}
  Z_{\mathrm{aux}}=\int_{\mathbb R}e^{-\beta K_{\mathrm{aux}}(p)}\,dp
  \in(0,\infty).
\end{equation*}
We can define
\begin{equation}
  \varphi_{\mathrm{aux}}(p_n)
  =Z_{\mathrm{aux}}^{-1}e^{-\beta K_{\mathrm{aux}}(p_n)}
\end{equation}
The symmetry of \(K_{\mathrm{aux}}\) ensures that momentum reflection at an
interface preserves the auxiliary kinetic energy. Its specific form is fixed
in the next section. The target density on \(\widehat\Gamma\) is defined by
\begin{equation}
  \label{eq:extended-target}
  \widehat\pi_N(x^N)
  =\pi'_N(q^N,p^N)\varphi_{\mathrm{aux}}(p_n)\chi_N(n).
\end{equation}
Because \(|I_N|=1\) and both momentum densities are normalized,
\begin{equation}
  \int_{\mathbb R^{d_N}}\pi'_N\,dp^N
  =
  \int_{I_N}\int_{\mathbb R}\int_{\mathbb R^{d_N}}
  \widehat\pi_N\,dp^N\,dp_n\,dn
  =\pi_N(q^N).
\end{equation}
Hence the extension preserves both the configuration marginal and the
relative probabilities between different particle-number sectors.

The target extended distribution can be written in a Gibbs form
\[\widehat\pi_N=Z^{-1}e^{-\beta\mathcal H_N}\chi_N,\]
with
\begin{equation}
  \label{eq:effective-hamiltonian}
  \mathcal H_N(x^N)
  =\mathcal H'_N(q^N,p^N)+K_{\mathrm{aux}}(p_n)
  +\beta^{-1}\log Z_{\mathrm{aux}}.
\end{equation}
The term \(\beta^{-1}\log Z_{\mathrm{aux}}\) is independent of \(N\) and may
be absorbed into the overall normalization. By contrast, \(Z_{p,N}\) varies
with the sector dimension and must be retained when comparing adjacent
sectors. These normalization terms are constant within each strip and
therefore do not contribute to the position forces. The next section defines
the within-sector dynamics and the corresponding interface transitions.

\section{Two Transdimensional Langevin Dynamics}
\label{sec:dynamics}
This section introduces two Markov processes on the extended state spaces.
The jump-mediated process on \(\Gamma'\) combines underdamped Langevin
dynamics within each sector with continuous-time reversible-jump transitions
between neighbouring sectors
\cite{green1995reversible,cappe2003reversible}. The auxiliary-variable-mediated
process on \(\widehat\Gamma\) instead uses a continuous auxiliary coordinate
to connect adjacent sectors. This construction is motivated by generalized
discontinuous Hamiltonian Monte Carlo (GDHMC), which extends Hamiltonian
sampling to state spaces of varying dimension \cite{li2026generalized}.

\subsection{A Jump-Mediated Transdimensional Langevin Dynamics}
\label{subsec:jump-process}

The jump-mediated process evolves on \(\Gamma'\). Conditional on the current
particle number \(N\), the physical variables
\(y_t^N=(q_t^N,p_t^N)\) follow the underdamped Langevin dynamics
\cite{leimkuhler2015molecular}
\begin{equation}
  \label{eq:jump-interior-langevin}
  \begin{aligned}
    dq_t^N
    &=\frac{p_t^N}{m}\,dt,\\
    dp_t^N
    &=-\nabla_{q^N}\mathcal U_N(q_t^N)\,dt
    -\gamma\frac{p_t^N}{m}\,dt
    +\sqrt{\frac{2\gamma}{\beta}}\,dW_t^N,
  \end{aligned}
\end{equation}
where \(W_t^N\) is a \(d_N\)-dimensional Brownian motion. This dynamics
preserves \(\pi'_N\) within each sector. For $N=0$, the equation is absent.

To allow the particle number to change, we further impose a continuous-time
jump process on the within-sector Langevin dynamics. From sector
\(N\), the set of admissible destination sectors is
\begin{equation}
  \mathcal N(N)=\{N-1,N+1\}\cap\mathbb N_0,
  \qquad
  \lambda_{N,M}=
  \begin{cases}
    \lambda, & M\in\mathcal N(N),\\
    0, & M\notin\mathcal N(N),
  \end{cases}
\end{equation}
where \(\lambda>0\). Thus a jump changes the particle number by exactly one.
For \(N\geq1\), insertion and deletion are driven by independent clocks of
rate \(\lambda\); for \(N=0\), only the clock for the transition
\(0\to1\) is present. At an upward proposal, an auxiliary variable
\(z=(q_{\mathrm{new}},p_{\mathrm{new}})\) is sampled from a normalized
density \(r_N(z\mid y^N)\) on \(\Omega\times\mathbb R^d\), and the candidate
state is
\begin{equation}
  \widetilde y^{N+1}=\mathcal I_N(y^N,z)
  =\bigl((q^N,q_{\mathrm{new}}),(p^N,p_{\mathrm{new}})\bigr).
\end{equation}
For a downward proposal, the reversed map \(\mathcal D_N\) removes the last
position--momentum pair. Thus, if
\(y^N=\mathcal I_{N-1}(y^{N-1},z)\), the proposed state is
\[\mathcal D_Ny^N=y^{N-1}.\]

For the append--remove map, whose Jacobian is one, the corresponding
Metropolis--Hastings probabilities are
\begin{align}
  \alpha_N^+(y^N,z)
  &=\min\left\{1,
    \frac{\pi'_{N+1}(\mathcal I_N(y^N,z))}
  {\pi'_N(y^N)r_N(z\mid y^N)}\right\},
  \label{eq:jump-insertion-acceptance}\\
  \alpha_N^-(y^N)
  &=\min\left\{1,
    \frac{\pi'_{N-1}(y^{N-1})r_{N-1}(z\mid y^{N-1})}
  {\pi'_N(y^N)}\right\},\qquad N\geq1,
  \label{eq:jump-deletion-acceptance}
\end{align}
where the second expression uses
\(y^N=\mathcal I_{N-1}(y^{N-1},z)\). An accepted proposal changes the active
sector; otherwise the state is left unchanged. These probabilities satisfy
\begin{equation}
  \pi'_N(y^N)r_N(z\mid y^N)\alpha_N^+(y^N,z)
  =\pi'_{N+1}(\mathcal I_N(y^N,z))
  \alpha_{N+1}^-(\mathcal I_N(y^N,z)).
\end{equation}
Together with the symmetric proposal intensities, this identity gives
pairwise detailed balance.

\subsection{An Auxiliary-Variable-Mediated Transdimensional Langevin Dynamics}
We now construct a Markov process on \(\widehat{\Gamma}\). In the interior of
each strip, the particle number is fixed and the process follows an
underdamped Langevin dynamics. When \(n\) reaches an integer endpoint, the
process either crosses into an adjacent sector or is reflected back into its
current sector. A sector change is achieved by the insertion or deletion
of physical variables.

For convenience, we collect the part of the effective Hamiltonian that does
not involve the auxiliary momentum into
\begin{equation}
  \label{eq:sector-free-energy}
  \mathcal G_N(q^N,p^N)
  =
  \mathcal U_N(q^N)+K_N(p^N)+\beta^{-1}\log Z_{p,N}.
\end{equation}
Up to the sector-independent constant \(\beta^{-1}\log Z_{\mathrm{aux}}\),
we then have
\(
  \mathcal H_N=\mathcal G_N+K_{\mathrm{aux}}.
\)

\subsubsection{Dynamics in the interior of a sector}

Throughout this section we take
\begin{equation}
  \label{eq:linear-auxiliary-kinetic-energy}
  K_{\mathrm{aux}}(p_n)=\frac{|p_n|}{m_n},
  \qquad m_n>0.
\end{equation}
Away from \(p_n=0\), this choice gives the constant normal speed
\(
  |\partial_{p_n}K_{\mathrm{aux}}|=1/m_n
\).

Suppose that the process is in sector \(N\) and \(n_t\in(N,N+1)\). Let
\(B_t\) be a one-dimensional Brownian motion and let \(W_t^N\) be a
\(d_N\)-dimensional Brownian motion independent of \(B_t\). The interior
dynamics is
\begin{equation}
  \label{eq:interior-langevin}
  \begin{aligned}
    dn_t
    &=\frac{\operatorname{sgn}(p_{n,t})}{m_n}\,dt,\\
    dp_{n,t}
    &=-\gamma_n\frac{\operatorname{sgn}(p_{n,t})}{m_n}\,dt
    +\sqrt{\frac{2\gamma_n}{\beta}}\,dB_t,\\
    dq_t^N
    &=\frac{p_t^N}{m}\,dt,\\
    dp_t^N
    &=-\nabla_{q^N}\mathcal U_N(q_t^N)\,dt
    -\gamma\frac{p_t^N}{m}\,dt
    +\sqrt{\frac{2\gamma}{\beta}}\,dW_t^N.
  \end{aligned}
\end{equation}
Here \(\gamma_n>0\) and \(\gamma>0\) are friction parameters, and we set
\(\operatorname{sgn}(0)=0\). The physical equations are absent when \(N=0\).
Since \(\mathcal U_N\) differs from \(U_N\) only by terms that are constant
within a sector, their gradients with respect to \(q^N\) agree.

The Hamiltonian is independent of \(n\) in the interior of \(I_N\), so there
is no force term in the equation for \(p_n\). The auxiliary and physical
variables evolve independently between interface hits and are coupled only by
the transition rule at an integer value of \(n\).

\subsubsection{Insertion proposals and effective energy changes}
\label{subsec:diff-insertion}
Write \(y^N=(q^N,p^N)\) for the physical phase-space variables. At the upper
boundary of sector \(N\), a candidate new particle
\begin{equation*}
  z=(q_{\mathrm{new}},p_{\mathrm{new}})
  \in\Omega\times\mathbb{R}^d
\end{equation*}
is drawn from a normalized proposal density
\begin{equation*}
  r_N(z\mid y^N),
  \qquad
  \int_{\Omega\times\mathbb{R}^d}r_N(z\mid y^N)\,dz=1.
\end{equation*}
The density is taken with respect to \(dq_{\mathrm{new}}\,dp_{\mathrm{new}}\)
and is assumed to be positive on its support. We use the append map
\begin{equation}
  \label{eq:append-map}
  \mathcal I_N(y^N,z)
  =
  \bigl((q^N,q_{\mathrm{new}}),(p^N,p_{\mathrm{new}})\bigr)
  =:\widetilde y^{N+1}.
\end{equation}
Its reverse removes the last position and momentum components. More general
insertion maps and particle-selection rules can be used, but their Jacobian
and selection probabilities must then be included in the proposal correction.

The proposal-corrected effective energy change for insertion is
\begin{equation}
  \label{eq:insertion-gap}
  \Delta\mathcal H_{N+1}^{+}(y^N,z)
  =
  \mathcal G_{N+1}\bigl(\mathcal I_N(y^N,z)\bigr)
  -\mathcal G_N(y^N)
  +\beta^{-1}\log r_N(z\mid y^N).
\end{equation}
In particular, the difference \(\mathcal G_{N+1}-\mathcal G_N\) contains the
change in potential and kinetic energy, the chemical-potential and
combinatorial terms in \(\mathcal U_N\), and the momentum-normalization term
\begin{equation*}
  \frac{d_{N+1}-d_N}{2\beta}
  \log\left(\frac{2\pi m}{\beta}\right).
\end{equation*}

Conversely, suppose that an \(N\)-particle state can be written as
\(y^N=\mathcal I_{N-1}(y^{N-1},z)\). The effective-energy change for deleting
the last particle is
\begin{equation}
  \label{eq:deletion-gap}
  \Delta\mathcal H_N^{-}(y^{N-1},z)
  =
  \mathcal G_{N-1}(y^{N-1})
  -\mathcal G_N\bigl(\mathcal I_{N-1}(y^{N-1},z)\bigr)
  -\beta^{-1}\log r_{N-1}(z\mid y^{N-1}).
\end{equation}
The insertion and deletion changes are exact opposites of one another when
evaluated on the same pair of states:
\begin{equation}
  \Delta\mathcal H_N^{-}(y^{N-1},z)
  =-\Delta\mathcal H_N^{+}(y^{N-1},z).
\end{equation}

\subsubsection{Transitions at the interfaces}

Let
\begin{equation*}
  \tau=\inf\{t>0:n_t\in\mathbb N_0\}
\end{equation*}
denote the next interface-hitting time. Boundary values at an integer interface are interpreted as one-sided limits from the adjacent sectors.

Consider first a trajectory approaching the upper boundary of sector \(N\),
so that
\begin{equation*}
  n_{\tau}=N+1,
  \qquad p_{n,\tau-}>0.
\end{equation*}
Draw \(z\sim r_N(\cdot\mid y_{\tau-}^N)\), compute
\(\Delta\mathcal H_{N+1}^{+}\), and define the candidate auxiliary momentum
\begin{equation}
  \label{eq:insertion-momentum}
  p_{n,\mathrm{cand}}
  =p_{n,\tau-}-m_n\Delta\mathcal H_{N+1}^{+}.
\end{equation}
If \(p_{n,\mathrm{cand}}>0\), the insertion is accepted and
\begin{equation*}
  y_{\tau}^{N+1}=\mathcal I_N(y_{\tau-}^N,z),
  \qquad
  p_{n,\tau}=p_{n,\mathrm{cand}}.
\end{equation*}
The process then moves into \(I_{N+1}\). If
\(p_{n,\mathrm{cand}}\leq0\), the proposal is rejected, the physical state is
unchanged, and the auxiliary momentum is reflected:
\begin{equation}
  y_{\tau}^{N}=y_{\tau-}^{N},
  \qquad
  p_{n,\tau}=-p_{n,\tau-}.
\end{equation}
The reflected process therefore returns to the interior of \(I_N\).

At the lower boundary of sector \(N\geq1\), the pre-hit state satisfies
\begin{equation*}
  n_{\tau}=N,
  \qquad p_{n,\tau-}<0.
\end{equation*}
Decompose the physical state as
\(y_{\tau-}^N=\mathcal I_{N-1}(y^{N-1},z)\), compute
\(\Delta\mathcal H_N^{-}\), and set
\begin{equation}
  \label{eq:deletion-momentum}
  p_{n,\mathrm{cand}}
  =p_{n,\tau-}+m_n\Delta\mathcal H_N^{-}.
\end{equation}
If \(p_{n,\mathrm{cand}}<0\), deletion is accepted and
\begin{equation}
  y_{\tau}^{N-1}=y^{N-1},
  \qquad
  p_{n,\tau}=p_{n,\mathrm{cand}}.
\end{equation}
Otherwise the deletion is rejected, the \(N\)-particle state is retained, and
\(p_{n,\tau}=-p_{n,\tau-}\). At \(n=0\), every attempted downward crossing is
reflected, which keeps the auxiliary coordinate nonnegative. Events for which
\(p_{n,\mathrm{cand}}=0\) are assigned to rejection. Under continuous momentum
and proposal densities, these events have probability zero.

For an accepted insertion, equations \eqref{eq:insertion-gap} and
\eqref{eq:insertion-momentum} imply the local balance identity
\begin{equation}
  \label{eq:interface-balance}
  \begin{aligned}
    &\exp\left[-\beta\left(
        \mathcal G_{N+1}(\mathcal I_N(y_{\tau-}^N,z))
        +K_{\mathrm{aux}}(p_{n,\mathrm{cand}})
    \right)\right]\\
    &\qquad=
    r_N(z\mid y_{\tau-}^N)
    \exp\left[-\beta\left(
        \mathcal G_N(y_{\tau-}^N)+K_{\mathrm{aux}}(p_{n,\tau-})
    \right)\right].
  \end{aligned}
\end{equation}
The deletion rule gives the reverse identity. For the append rule used here,
the dimension-matching transformation of \((y^N,z,p_n)\) is triangular, up to
a coordinate permutation, and has unit absolute Jacobian. Reflection also has
unit absolute Jacobian and preserves the auxiliary kinetic energy because
\(K_{\mathrm{aux}}\) is even. Together with the common normal speed \(1/m_n\),
these identities give the local flux balance underlying invariance of the
extended target distribution.

\subsubsection{Relation to GDHMC}
The auxiliary-variable-mediated process is closely related to the generalized
discontinuous Hamilton Monte Carlo (GDHMC) construction
\cite{li2026generalized}. The Langevin dynamics
\eqref{eq:interior-langevin} can be split into a deterministic step
\(\mathcal D\) and a stochastic step \(\mathcal R\).
In the interior of \(I_N\), the deterministic step is
\begin{equation*}
  \mathcal D:\qquad
  \begin{aligned}
    \dot n&=\frac{\operatorname{sgn}(p_n)}{m_n},
    &\dot p_n&=0,\\
    \dot q^N&=\frac{p^N}{m},
    &\dot p^N&=-\nabla_{q^N}\mathcal U_N(q^N).
  \end{aligned}
\end{equation*}
At an integer interface, \(\mathcal D\) is completed by the insertion,
deletion, and reflection rules above. Thus it includes the
proposal-corrected change of \(p_n\) in
\eqref{eq:insertion-momentum}--\eqref{eq:deletion-momentum}.
The stochastic step freezes \((n,q^N)\) and evolves only the momenta:
\begin{equation*}
  \mathcal R:\qquad
  \begin{aligned}
    dp_{n,t}
    &=-\gamma_n\frac{\operatorname{sgn}(p_{n,t})}{m_n}\,dt
    +\sqrt{\frac{2\gamma_n}{\beta}}\,dB_t,\\
    dp_t^N
    &=-\gamma\frac{p_t^N}{m}\,dt
    +\sqrt{\frac{2\gamma}{\beta}}\,dW_t^N,
    \qquad dn_t=dq_t^N=0.
  \end{aligned}
\end{equation*}
Its invariant density is
\begin{equation*}
  \varphi_N(p^N)\varphi_{\mathrm{aux}}(p_n)
  =\frac{1}{Z_{p,N}}
  e^{-\beta K_N(p^N)}
  \frac{\beta}{2m_n}
  e^{-\beta |p_n|/m_n}.
\end{equation*}
In the idealized full-refresh limit (for example, $\gamma\to\infty$ and $\gamma_n\to\infty$), the stochastic step is replaced by
independent draws from this invariant density:
\begin{equation*}
  p^N\sim\mathcal N\left(0,\frac{m}{\beta}I_{d_N}\right),\quad
  p_n\sim\operatorname{Laplace}\left(0,\frac{m_n}{\beta}\right).
\end{equation*}
One split update then takes the form
\begin{equation*}
  (n_k,q_k^N)
  \xrightarrow{\text{refresh }(p_k^N,p_{n,k})}
  (n_k,p_{n,k},q_k^N,p_k^N)
  \xrightarrow{\mathcal D\ \text{ with interface transitions}}
  (n_{k+1},p_{n,k+1},q_{k+1}^{N_{k+1}},p_{k+1}^{N_{k+1}}),
\end{equation*}
which has the form of a GDHMC update: a full momentum refresh followed by a
deterministic discontinuous Hamiltonian trajectory.

In the next section, we derive the master equation by combining the
Fokker--Planck operators in the strip interiors with the singular probability
flux generated by the interface transitions.

\section{Master Equation for the Transdimensional Processes}
\label{sec:master-equations}
In this section, we derive the master equation for the two dynamics above. The purpose of deriving the master equations is not only to describe the
evolution of the two processes, but also to verify that the prescribed
extended grand canonical distributions are their invariant measures. The
jump-mediated process combines within-sector diffusion with random jumps
between neighbouring sectors. The auxiliary-variable-mediated process combines
diffusion in the interior of each strip with transitions at the integer
interfaces. Their forward equations therefore contain the Fokker--Planck
operator in each sector together with jump or singular boundary terms. A
stationary solution of these equations gives a direct check of whether the
sampling dynamics preserves the desired distribution.

This issue is also relevant for continuous fractional component Monte Carlo
(CFCMC) methods \cite{shi2007cfc}. CFCMC improves particle insertion and
deletion by introducing a fractional coupling coordinate and a biasing
potential. In practical CFCMC calculations, the resulting estimates can be
sensitive to the treatment of the coupling coordinate and the bias; systematic
errors in chemical-potential estimates have been reported
\cite{rahbari2019cfc}. Thus, CFCMC does not by itself provide a direct
verification that the grand canonical target is an exact invariant measure.
In contrast, the master equations below make this verification explicit for
the two processes considered here.

\subsection{Jump-mediated process}

For \(N\geq0\), let
\[
  E_N=\Omega^N\times\mathbb R^{d_N},
  \qquad
  E'_N=E_N\cup\{\emptyset^N\},
\]
where \(E_0\) is a singleton and \(\emptyset^N\) denotes the inactive state of
the \(N\)-th component. Define
\[
  \mathsf E_N
  =\left\{X=(x^i)_{i\geq0}\in\prod_{i\geq0}E'_i:
  x^N\in E_N,\quad x^i=\emptyset^i\ \text{for }i\neq N\right\},
  \qquad
  \mathsf E=\bigsqcup_{N\geq0}\mathsf E_N.
\]
Thus exactly one component of \(X_t=(x_t^0,x_t^1,\ldots)\) is active at
each time. For the state whose
\(N\)-th component equals \(x\in E_N\), we write
\begin{equation}
  \iota_N(x)\in\mathsf E_N. 
  \label{eq:iota}
\end{equation}
Here \(\iota_N:E_N\to\mathsf E_N\) embeds \(x\) into the full state
space by placing it in the \(N\)-th component and setting every other
component to its inactive state. For a finitely supported family
\(F=(f_N)_{N\geq0}\), with \(f_N\in C_c^2(E_N)\), extend each \(f_N\) to
\(E'_N\) by \(f_N(\emptyset^N)=0\), and set
\begin{equation*}
  F(X)=\sum_{N=0}^{\infty}f_N(x^N).
\end{equation*}

Let \(\mathcal N(N)=\{N-1,N+1\}\cap\mathbb N_0\) to be the possible destination sectors starting from $N$. For
\(X\in\mathsf E_N\), \(M\in\mathcal N(N)\), and \(y\in E_M\), define the
component update \(\mathcal J_{N,M}(X,y)\in\mathsf E_M\) by
\begin{equation}
  [\mathcal J_{N,M}(X,y)]^i
  =
  \begin{cases}
    \emptyset^N, & i=N,\\
    y, & i=M,\\
    x^i, & i\notin\{N,M\}.
  \end{cases}
  \label{eq:componentwise-jump-map}
\end{equation}
Hence a jump deactivates the \(N\)-th component and activates the \(M\)-th
component.

Let \(Q_{N,M}(x,dy)\) be the proposal kernel in Section~\ref{subsec:jump-process},
\(\lambda_{N,M}(x)\) its proposal intensity, and
\(\alpha_{N,M}(y;x)\) the acceptance probability. The rate kernel of
accepted updates is
\begin{equation}
  K_{N,M}(x,dy)
  :=\lambda_{N,M}(x)\alpha_{N,M}(y;x)Q_{N,M}(x,dy).
  \label{eq:accepted-jump-kernel}
\end{equation}
For the append--remove rule,
\begin{align}
  Q_{N,N+1}(x,A)
  &=\int_{\Omega\times\mathbb R^d}
  \mathbf 1_A\!\left(\mathcal I_N(x,z)\right)r_N(z\mid x)\,dz,
  \label{eq:insertion-proposal-kernel}\\
  Q_{N,N-1}(x,A)
  &=\mathbf 1_A\!\left(\mathcal D_Nx\right),\qquad N\geq1.
  \label{eq:deletion-proposal-kernel}
\end{align}
These conditional kernels may be singular with respect to the Lebesgue
measure of the destination component. Rejected proposals leave every
component unchanged and therefore do not enter the generator.

Applying the It\^o formula between successive jump times and adding the jump
increments gives
\begin{equation}
\begin{split}
  F(X_t)-F(X_0)
  ={}&\int_0^t\sum_{N=0}^{\infty}
  \mathbf 1_{\mathsf E_N}(X_{s-})
  \cL_N^{q,p}f_N(x_{s-}^N)\,ds+M_t^c \\
  &+\sum_{0<r\leq t}\sum_{i=0}^{\infty}
  \bigl[f_i(x_r^i)-f_i(x_{r-}^i)\bigr],
  \label{eq:pathwise-jump-ito}
\end{split}
\end{equation}
where \(M_t^c\) is the continuous martingale generated by the Brownian
motion, $\cL_N^{q,p}$ is the backward generator of the active component between jumps. Since the active component follows the Langevin dynamics of
Section~\ref{subsec:jump-process} between jumps. Its backward generator is
\begin{equation}
  \cL_N^{q,p}f_N
  =\frac{p^N}{m}\cdot\nabla_{q^N}f_N
  -\left(\nabla_{q^N}\mathcal U_N(q^N)
  +\gamma\frac{p^N}{m}\right)\cdot\nabla_{p^N}f_N
  +\frac{\gamma}{\beta}\Delta_{p^N}f_N,
  \label{eq:jump-interior-backward-generator}
\end{equation}
with \(\cL_0^{q,p}=0\). We also set
\(\cL_N^{q,p}f_N(\emptyset^N)=0\).

 If the update at time \(r\) is from component \(N\) to component
\(M\), only these two components change. Therefore
\begin{equation}
\begin{split}
  F(X_r)-F(X_{r-})
  &=[f_N(\emptyset^N)-f_N(x_{r-}^N)]
  +[f_M(x_r^M)-f_M(\emptyset^M)]\\
  &=f_M(x_r^M)-f_N(x_{r-}^N).
  \label{eq:componentwise-jump-increment}
\end{split}
\end{equation}

For \(X\in\mathsf E_N\), the expected contribution of accepted updates over
a time interval of length \(h\) is
\[
  h\sum_{M\in\mathcal N(N)}\int_{E_M}
  \bigl[F(\mathcal J_{N,M}(X,y))-F(X)\bigr]
  K_{N,M}(x^N,dy)+o(h).
\]
Combining this with \eqref{eq:pathwise-jump-ito} yields the
backward generator on the full componentwise state space:
\begin{equation}
\begin{split}
  (\mathscr{L}^JF)(X)
  =\sum_{N=0}^{\infty}\mathbf 1_{\mathsf E_N}(X)
  \bigg\{&\cL_N^{q,p}f_N(x^N)\\
    &+\sum_{M\in\mathcal N(N)}\int_{E_M}
    \bigl[F(\mathcal J_{N,M}(X,y))-F(X)\bigr]
  K_{N,M}(x^N,dy)\bigg\}.
  \label{eq:jump-backward-generator}
\end{split}
\end{equation}
By \eqref{eq:componentwise-jump-increment}, the integrand in the second line
is \(f_M(y)-f_N(x^N)\).

For a measurable set \(A\subset E_N\), define the active-state measure of
the \(N\)-th component by
\begin{equation}
  \mu_N(t,A):=\mathbb P(x_t^N\in A).
  \label{eq:component-active-measure}
\end{equation}
Each \(\mu_N\) is a subprobability measure and
\(\sum_{N\geq0}\mu_N(t,E_N)=1\). Since \(\mu_N\) records only the active part of the \(N\)-th component and excludes the atom at \(\emptyset^N\), its total mass is the probability that this component is active. Hence, taking expectations in
\eqref{eq:pathwise-jump-ito} gives the weak
forward equation
\begin{align}
  \frac{d}{dt}\sum_{N=0}^{\infty}\int_{E_N}f_N(x)\,\mu_N(t,dx)
  ={}&\sum_{N=0}^{\infty}\int_{E_N}
  \cL_N^{q,p}f_N(x)\,\mu_N(t,dx)\notag\\
  &+\sum_{N=0}^{\infty}\sum_{M\in\mathcal N(N)}
  \int_{E_N}\int_{E_M}
  [f_M(y)-f_N(x)]K_{N,M}(x,dy)\,\mu_N(t,dx).
  \label{eq:jump-weak-master-equation}
\end{align}

Set
\[
  \kappa_N(x):=\sum_{M\in\mathcal N(N)}K_{N,M}(x,E_M)
\]
and, for a measure \(\eta\) on \(E_M\), define the transported measure
\[
  (\eta K_{M,N})(A)
  :=\int_{E_M}K_{M,N}(x,A)\,\eta(dx),
  \qquad A\subset E_N.
\]
Reindexing the gain and loss term in \eqref{eq:jump-weak-master-equation} gives the componentwise measure-valued Fokker--Planck system
\begin{equation}
  \partial_t\mu_N
  =\cA_N^J \mu_N
  +\sum_{M\in\mathcal N(N)}\mu_MK_{M,N}
  -\kappa_N\mu_N,
  \qquad N\geq0,
  \label{eq:jump-measure-master-equation}
\end{equation}
where $\cA_N^J:=(\cL^{q,p}_N)^*$ is the adjoint of the generator $\cL^{q,p}_N$.
This is the natural form of the equation for the append--remove kernels in
\eqref{eq:insertion-proposal-kernel}--\eqref{eq:deletion-proposal-kernel}.

To obtain a density form, let \(m_N\) be Lebesgue measure on \(E_N\), with
unit mass on \(E_0\), and suppose
\(\mu_N(t,dx)=\rho_N(t,x)m_N(dx)\). We use $dx$ to denote the Lebesgue measure $m_N(dx)$ later for convenience. The adjoint of the interior generator is
\begin{equation}
  \cA_N^J\rho_N
  =-\nabla_{q^N}\cdot\left(\frac{p^N}{m}\rho_N\right)
  +\nabla_{p^N}\cdot\left[
    \left(\nabla_{q^N}\mathcal U_N(q^N)
  +\gamma\frac{p^N}{m}\right)\rho_N\right]
  +\frac{\gamma}{\beta}\Delta_{p^N}\rho_N,
  \label{eq:jump-interior-forward-generator}
\end{equation}
where \(\cA_0^J=0\).
The density equation for the \(N\)-th component is then
\begin{equation}
  \partial_t\rho_N
  =\cA_N^J\rho_N
  +\cQ^J_{N,N-1}\rho_{N-1}
  +\cQ^J_{N,N}\rho_N
  +\cQ^J_{N,N+1}\rho_{N+1},
  \label{eq:jump-fpe-component}
\end{equation}
where nonexistent terms are omitted. Here, the gain operator is
\begin{equation}
  \cQ^J_{N,M}\rho_M
  :=\rho_M K_{M,N},
  \qquad M\in\mathcal N(N),
  \label{eq:jump-gain-operator}
\end{equation}
and the diagonal operator is
\begin{equation}
  \cQ^J_{N,N}\rho_N=-\kappa_N\rho_N.
  \label{eq:jump-loss-operator}
\end{equation}
Equivalently, with
\(\boldsymbol\rho=(\rho_0,\rho_1,\ldots)^{\mathsf T}\) and
\(\mathbf A^J=\operatorname{diag}(\cA_0^J,\cA_1^J,\ldots)\),
\begin{equation}
  \partial_t\boldsymbol\rho
  =\bigl(\mathbf A^J+\mathbf Q^J\bigr)\boldsymbol\rho,
  \qquad
  \mathbf Q^J=
  \begin{pmatrix}
    \cQ^J_{0,0} & \cQ^J_{0,1} &                 &                 \\
    \cQ^J_{1,0} & \cQ^J_{1,1} & \cQ^J_{1,2}    &                 \\
    & \ddots       & \ddots          & \ddots          \\
    &              & \cQ^J_{N,N-1}   & \cQ^J_{N,N}
    & \cQ^J_{N,N+1} \\
    &              &                 & \ddots
    & \ddots
  \end{pmatrix}.
  \label{eq:jump-fpe-family}
\end{equation}


\begin{proposition}[Invariant measure of the jump-mediated process]
\label{prop:invariant-measure-jump}
  Assume that \(\pi'\) is normalizable, that the boundary terms associated with
  the interior Langevin operators vanish, and that the accepted rate kernels
  satisfy the Metropolis--Hastings balance relation of Section~\ref{subsec:jump-process}. Then
  \begin{equation}
    \Pi^J(dX)
    =\sum_{N=0}^{\infty}\int_{E_N}
    \delta_{\iota_N(x)}(dX)\pi'_N(x)dx
    \label{eq:componentwise-jump-invariant-measure}
  \end{equation}
  is invariant for the jump-mediated process, where $\iota_N(x)$ is introduced in \eqref{eq:iota}.  Its configuration marginal is
  the grand canonical distribution \(\pi\). 
\end{proposition}

\begin{proof}
  We give a simplified balance argument here. The full componentwise kernel
  calculation is deferred to Appendix~\ref{app:jump}.
  The within-component Langevin dynamics preserves \(\pi'_N\), so
  \begin{equation}
    \cA_N^J\pi'_N=0.
    \label{eq:jump-stationary-interior}
  \end{equation}
  Moreover, the Metropolis--Hastings rule gives, as measures on
  \(E_N\times E_M\),
  \begin{equation}
    \pi'_N(x)K_{N,M}(x,dy)dx
    =\pi'_M(y)K_{M,N}(y,dx)dy,
    \qquad M\in\mathcal N(N).
    \label{eq:jump-kernel-detailed-balance}
  \end{equation}
  Integrating over the source variable and summing over the neighbouring
  components yields
  \begin{equation}
    \sum_{M\in\mathcal N(N)}\int_{E_M} \pi'_M(y)K_{M,N}(y,dx)dy
    =\kappa_N\pi'_N(x) dx.
    \label{eq:jump-stationary-jump-balance}
  \end{equation}
  Thus the gain and loss terms in every component of
  \eqref{eq:jump-measure-master-equation} cancel, while
  \eqref{eq:jump-stationary-interior} cancels the interior term. Hence
  \(\Pi^J\) is stationary. Finally, integrating each \(\pi'_N\) over \(p^N\)
  and summing over \(N\) gives \(\pi\).
\end{proof}

\subsection{Auxiliary-variable-mediated process}

The auxiliary-variable-mediated process evolves within each strip and
changes its active sector only at an integer interface. Crossings and
reflections redistribute probability at these interfaces, so the forward
equation must include both the interior Fokker--Planck operator and the
boundary flux. We derive these contributions from the pathwise It\^o
formula and then verify the invariant measure.

\subsubsection{Pathwise It\^o formula}

We retain the componentwise representation of the preceding subsection. For each \(N\geq0\), let
\[
  \widehat E_N=I_N\times\mathbb R\times\Omega^N\times\mathbb R^{d_N},
  \qquad \widehat E'_N=\widehat E_N\cup\{\emptyset^N\}.
\]
For \(x\in\widehat E_N\), let \(\widehat\iota_N(x)\) denote the sequence \((x^i)_{i\geq 0}\)
whose \(N\)-th component \(x^N\) is \(x\) and all others are inactive \(\emptyset^i\)'s. Then
\begin{equation}
    \widehat{\mathsf E}_N=\widehat\iota_N(\widehat E_N),
    \qquad
    \widehat{\mathsf E}=\bigsqcup_{N\geq0}\widehat{\mathsf E}_N.
    \label{eq:iota-hat}
\end{equation}
  
Here \(\widehat{\iota}_N:\widehat E_N\to \widehat{\mathsf E}_N\) embeds \(x\) into the full state
space by placing it in the \(N\)-th component and setting every other
component to its inactive state.
Write \(X_t=(x_t^N)_{N\geq0}\), where exactly one component belongs to
\(\widehat E_N\) and all others equal their inactive states. For a finitely
supported test family \(F=(f_N)_{N\geq0}\), set
\[
  f_N(\emptyset^N)=0,
  \qquad F(X)=\sum_{N=0}^{\infty}f_N(x^N).
\]
We take \(f_N\) to be
smooth in the strip interior and to have one-sided limits at its endpoints.
At an interface, the pre- and post-hit states are evaluated from their
respective strips.

Applying It\^o's formula on successive intervals between interface
hits and summing the increments gives
\begin{equation}
    \begin{split}
        F(X_t)-F(X_0)
        ={}&\int_0^t\sum_{N=0}^{\infty}
        \mathbf 1_{\widehat{\mathsf E}_N}(X_{s-})
        \mathcal L_N^I f_N(x_{s-}^N)\,ds+M_t^c \\
        &+\sum_{0<\tau\leq t}\sum_{i=0}^{\infty}
        \bigl[f_i(x_\tau^i)-f_i(x_{\tau-}^i)\bigr],
    \end{split}
    \label{eq:interface-pathwise-ito}
\end{equation}
where \(M_t^c\) is the continuous martingale and the last sum runs over
interface events. For an accepted transition from
\(N\) to \(M\), only these two components change, so
\begin{equation}
\begin{split}
  F(X_\tau)-F(X_{\tau-})
  &=[f_N(\emptyset^N)-f_N(x_{\tau-}^N)]
  +[f_M(x_\tau^M)-f_M(\emptyset^M)]\\
  &=f_M(x_\tau^M)-f_N(x_{\tau-}^N).
  \label{eq:componentwise-interface-increment}
\end{split}
\end{equation}
For reflection, the active component remains \(N\), and the increment is
\(f_N(x_\tau^N)-f_N(x_{\tau-}^N)\).
Thus the integral in \eqref{eq:interface-pathwise-ito} describes
within-strip evolution, while the jump sum records the interface rule.

\subsubsection{Interior and interface contributions}
Taking expectations in \eqref{eq:interface-pathwise-ito} and using
\(\mathbb E[M_t^c]=0\) gives
\begin{equation}
    \begin{split}
  \mathbb E[F(X_t)]-\mathbb E[F(X_0)]
  ={}&\int_0^t\sum_{i=0}^{\infty}\int_{\widehat E_i}
  (\mathcal L_i^I f_i)(x^i)\rho_i(s,x^i)\,dx^i\,ds\\
  &+\mathbb E\!\left[\sum_{0<\tau\leq t}\sum_{i=0}^{\infty}
  \bigl(f_i(x_\tau^i)-f_i(x_{\tau-}^i)\bigr)\right],
  \label{eq:interface-expected-ito}
    \end{split}
\end{equation}
where $\cL_N^{I}$ is the backward generator of the active component in the interior of $I_N$. Since the active component follows the Langevin dynamics of
Section~\ref{eq:interior-langevin}, its backward generator is
\begin{equation}
\begin{split}
  \mathcal L_N^I f_N
  ={}&v(p_n)\partial_n f_N
  -\gamma_n v(p_n)\partial_{p_n}f_N
  +\frac{\gamma_n}{\beta}\partial_{p_n}^2 f_N \\
  &+\frac{p^N}{m}\cdot\nabla_{q^N}f_N
  -\left(\nabla_{q^N}\mathcal U_N
  +\gamma\frac{p^N}{m}\right)\cdot\nabla_{p^N}f_N
  +\frac{\gamma}{\beta}\Delta_{p^N}f_N,
  \label{eq:interface-interior-generator}
\end{split}
\end{equation}
with \(v(p_n)=\operatorname{sgn}(p_n)/m_n\) and the physical terms omitted when \(N=0\).

To pass to the forward equation, let \(\rho_N(t,x^N)\) be the density of
the active \(N\)-th component on
\(\widehat E_N\), so that
\(\sum_N\int_{\widehat E_N}\rho_N(t,x^N)\,dx^N=1\). We first derive the adjoint of $\cL^I_i$ in \eqref{eq:interface-expected-ito}.
We define the weak adjoint
\(\mathcal A_N^I\) by
\begin{equation}
  \langle f_N,\mathcal A_N^I\rho_N\rangle
  :=\int_{\widehat E_N}(\mathcal L_N^I f_N)\rho_N\,dx^N.
  \label{eq:interface-forward-operator}
\end{equation}
Hence, $\mathcal{A}^I_N$ includes boundary flux at the endpoints of $I_N$. Indeed, integration by parts gives
\begin{equation}
    \langle f_N,\mathcal A_N^I\rho_N\rangle
    ={}\int_{\widehat E_N}
    f_N(\mathcal L_N^I)^*_{\mathrm{int}}\rho_N\,dx^N+\left[\int_{\Xi_N}f_N(n,\xi^N)
      v(p_n)\rho_N(n,\xi^N)\,d\xi^N
    \right]_{n=N^+}^{n=(N+1)^-},
  \label{eq:interface-transport-traces}
\end{equation}
where \((\mathcal L_N^I)^*_{\mathrm{int}}\) is the formal adjoint in the
strip interior and \(\Xi_N=\{(p_n,q^N,p^N)\}\). In other words, we have
\begin{equation}
    \cA^I_N \rho_N= (\mathcal L_N^I)^*_{\mathrm{int}}\rho_N+ \delta(n-(N+1))v(p_n)\rho_N-\delta(n-N)v(p_n)\rho_N
    \label{eq:interface-transport-traces-strong}
\end{equation}

The interface contribution in \eqref{eq:interface-expected-ito} is the
expected change of the test function at crossings and reflections. Let
\(\Gamma_i\) be the expected counting measure of the pre- and post-event
states for interface events affecting component \(i\). Then
\begin{equation}
  \begin{aligned}
    &\mathbb E\!\left[\sum_{0<\tau\leq t}\sum_{i=0}^{\infty}
      \bigl(f_i(x_\tau^i)-f_i(x_{\tau-}^i)\bigr)\right]\\
    &\quad=\sum_{i=0}^{\infty}
      \int_{(0,t]\times\widehat E_i'\times\widehat E_i'}
      \bigl[f_i(x^i)-f_i(x_-^i)\bigr]
      \,\Gamma_i(ds,dx^i,dx_-^i)
      :=\int_0^t\mathcal B_s(F,\rho)\,ds.
  \end{aligned}
  \label{eq:interface-jump-expectation}
\end{equation}
The boundary flux representation of \(\Gamma_i\) is given in
Appendix~\ref{app:interface-adjoint}. We now separate \(\mathcal B_s\)
into the six contributions associated with the two faces of each strip.

Fix the time \(s\) and write \(y^N=(q^N,p^N)\in E_N\). With
\(n_N^-=N^+\) and \(n_N^+=(N+1)^-\), define the one-sided traces
\[
  f_N^\pm(p_n,y^N)=f_N(n_N^\pm,p_n,y^N),
  \qquad
  \rho_N^\pm(p_n,y^N)=\rho_N(s-,n_N^\pm,p_n,y^N).
\]
All integration variables below describe states before an interface event.
For insertion from sector \(N\), let \(z\) be drawn from
\(r_N(z\mid y^N)\) on \(\mathcal Z=\Omega\times\mathbb R^d\).
For deletion from sector \(N\geq1\), write
\(y^N=\mathcal I_{N-1}(y^{N-1},z)\), so that
\(\mathcal D_Ny^N=y^{N-1}\). The candidate momenta and acceptance
indicators are
\[
  \begin{aligned}
    p_N^+&=p_n-m_n\Delta\mathcal H_{N+1}^+(y^N,z),
    &a_N^+&=\mathbf1_{\{p_N^+>0\}},\\
    p_N^-&=p_n+m_n\Delta\mathcal H_N^-(y^{N-1},z),
    &a_N^-&=\mathbf1_{\{p_N^-<0\}},\qquad N\geq1.
  \end{aligned}
\]
The first rule applies to \(p_n>0\) at the upper face, and the second to
\(p_n<0\) at the lower face. Averaging over the insertion proposal gives
\[
  \overline a_N^+(p_n,y^N)
  =\int_{\mathcal Z}a_N^+(p_n,y^N,z)r_N(z\mid y^N)\,dz.
\]
At \(N=0\), set \(a_0^-=0\), since every downward hit is reflected.
The dependence of \(p_N^\pm\) and \(a_N^\pm\) on the integration variables
is suppressed below. In the incoming terms, the arrival state is evaluated
only when the corresponding acceptance indicator equals one. We can now write
\begin{equation}
  \begin{aligned}
    \mathcal B_s(F,\rho)=\sum_{N=0}^{\infty}\Bigl(
      &\mathcal B_N^{+,\mathrm{out}}
       +\mathcal B_N^{+,\mathrm{ref}}
       +\mathcal B_N^{+,\mathrm{in}}\\
      &+\mathcal B_N^{-,\mathrm{out}}
       +\mathcal B_N^{-,\mathrm{ref}}
       +\mathcal B_N^{-,\mathrm{in}}\Bigr).
  \end{aligned}
  \label{eq:interface-boundary-decomposition}
\end{equation}
Here the superscript "\(+\)" and "\(-\)" refer to the upper and lower faces, respectively. 

\begin{enumerate}
  \item \textit{Accepted insertion out of sector \(N\) at \(n=N+1\).}
  The \(N\)-th component becomes inactive, so its test-function increment
  is \(-f_N^+\). The contribution is
  \[
    \mathcal B_N^{+,\mathrm{out}}
    =-\frac{1}{m_n}\int_{E_N}\int_0^\infty
      f_N^+(p_n,y^N)\overline a_N^+(p_n,y^N)
      \rho_N^+(p_n,y^N)\,dp_n\,dy^N.
  \]

  \item \textit{Rejected insertion and reflection at \(n=N+1\).}
  The physical state remains \(y^N\), while the auxiliary momentum changes
  from \(p_n\) to \(-p_n\). Thus
  \[
    \begin{aligned}
      \mathcal B_N^{+,\mathrm{ref}}
      =\frac{1}{m_n}\int_{E_N}\int_0^\infty
        &\bigl[f_N^+(-p_n,y^N)-f_N^+(p_n,y^N)\bigr]\\
        &\times\bigl[1-\overline a_N^+(p_n,y^N)\bigr]
        \rho_N^+(p_n,y^N)\,dp_n\,dy^N.
    \end{aligned}
  \]
  The rejection factor is \(1-\overline a_N^+\), corresponding to
  \(p_N^+\leq0\).

  \item \textit{Accepted deletion from sector \(N+1\) into sector \(N\).}
  The incoming state reaches the upper face of \(I_N\) with momentum
  \(p_{N+1}^-<0\) and physical variables
  \(\mathcal D_{N+1}y^{N+1}\). Since the \(N\)-th component was inactive
  before this event, its increment is the arrival value of \(f_N^+\):
  \[
    \begin{aligned}
      \mathcal B_N^{+,\mathrm{in}}
      =\frac{1}{m_n}\int_{E_{N+1}}\int_{-\infty}^0
        &f_N^+\bigl(p_{N+1}^-,\mathcal D_{N+1}y^{N+1}\bigr)\\
        &\times a_{N+1}^-\rho_{N+1}^-(p_n,y^{N+1})
        \,dp_n\,dy^{N+1}.
    \end{aligned}
  \]
  There is no proposal density here because deletion removes the last
  particle deterministically.

  \item \textit{Accepted deletion out of sector \(N\) at \(n=N\).}
  For \(N\geq1\), the \(N\)-th component becomes inactive and contributes
  \(-f_N^-\):
  \[
    \mathcal B_N^{-,\mathrm{out}}
    =-\frac{1}{m_n}\int_{E_N}\int_{-\infty}^0
      f_N^-(p_n,y^N)a_N^-\rho_N^-(p_n,y^N)\,dp_n\,dy^N.
  \]
  This term vanishes for \(N=0\).

  \item \textit{Rejected deletion and reflection at \(n=N\).}
  The particle number stays at \(N\), and the momentum is reflected:
  \[
    \begin{aligned}
      \mathcal B_N^{-,\mathrm{ref}}
      =\frac{1}{m_n}\int_{E_N}\int_{-\infty}^0
        &\bigl[f_N^-(-p_n,y^N)-f_N^-(p_n,y^N)\bigr]\\
        &\times(1-a_N^-)\rho_N^-(p_n,y^N)\,dp_n\,dy^N.
    \end{aligned}
  \]
  With \(a_0^-=0\), this formula also describes mandatory reflection at
  \(n=0\).

  \item \textit{Accepted insertion from sector \(N-1\) into sector \(N\).}
  For \(N\geq1\), the arriving state has momentum \(p_{N-1}^+>0\) and
  physical variables \(\mathcal I_{N-1}(y^{N-1},z)\). Its contribution is
  \[
    \begin{aligned}
      \mathcal B_N^{-,\mathrm{in}}
      =\frac{1}{m_n}\int_{E_{N-1}}\int_0^\infty
        &\rho_{N-1}^+(p_n,y^{N-1})\int_{\mathcal Z}
          a_{N-1}^+r_{N-1}(z\mid y^{N-1})\\
        &\times f_N^-\bigl(p_{N-1}^+,\mathcal I_{N-1}(y^{N-1},z)\bigr)
          \,dz\,dp_n\,dy^{N-1}.
    \end{aligned}
  \]
  The proposal integral averages over the new particle variables.
  We set \(\mathcal B_0^{-,\mathrm{in}}=0\).
\end{enumerate}

Each term contains the normal speed \(1/m_n\), because
\(\dot n=\operatorname{sgn}(p_n)/m_n\). Multiplying this speed by the outgoing boundary density gives the probability flux per unit time.
The two incoming terms are written in pre-event variables, so the momentum shifts appear in the test functions. Changing to arrival variables moves these shifts into the densities and gives the operators in
Appendix~\ref{app:interface-adjoint}. Each accepted crossing contributes a
loss in its departure sector and a gain in its arrival sector. Reflection
changes the auxiliary momentum without changing the active sector.

\subsubsection{Forward equation and invariant measure}

Differentiating \eqref{eq:interface-expected-ito} and using
\eqref{eq:interface-jump-expectation} gives
\begin{equation}
  \frac{d}{dt}\langle F,\rho(t)\rangle
  =\sum_{N=0}^{\infty}\int_{\widehat E_N}
  (\mathcal L_N^I f_N)(x)\rho_N(t,x)\,dx
  +\mathcal B_t(F,\rho),
  \label{eq:weak-master-equation}
\end{equation}
where
\(\langle F,\rho\rangle=\sum_N\int_{\widehat E_N}f_N\rho_N\,dx\).
Define the interface operator \(\mathcal Q\) by
\begin{equation}
  \sum_{N=0}^{\infty}
  \langle f_N,(\mathcal Q\rho)_N\rangle
  =\mathcal B_t(F,\rho).
  \label{eq:boundary-operator-duality}
\end{equation}
By \eqref{eq:interface-forward-operator}, the componentwise forward
system is
\begin{equation}
  \partial_t\rho_N
  =\mathcal A_N^I\rho_N
  +\mathcal Q_{N,N-1}\rho_{N-1}
  +\mathcal Q_{N,N}\rho_N
  +\mathcal Q_{N,N+1}\rho_{N+1},
  \qquad N\geq 0,
  \label{eq:coupled-master-equation}
\end{equation}
Here \(\mathcal A_N^I\rho_N\) describes the physical and auxiliary
Langevin dynamics at fixed \(N\), including the endpoint transport flux
in \eqref{eq:interface-transport-traces-strong}.
The term \(\mathcal Q_{N,N-1}\rho_{N-1}\) gives the incoming flux
from accepted insertions in sector \(N-1\).
The diagonal term \(\mathcal Q_{N,N}\rho_N\) subtracts the outgoing
flux at every interface hit and adds the flux returned by reflection.
The term \(\mathcal Q_{N,N+1}\rho_{N+1}\) gives the incoming flux
from accepted deletions in sector \(N+1\).
Each interface term carries the normal speed \(1/m_n\), which converts
boundary density into probability flux. For $N=0$, both $\cA^I_0\rho_0$ and $\cQ_{N,N-1}\rho_{N-1}$ vanish.
Equivalently, the operator form of the coupled Fokker--Planck system is
\begin{equation}
  \frac{\partial}{\partial t}
  \begin{pmatrix}
    \rho_0\\ \rho_1\\ \rho_2\\ \vdots
  \end{pmatrix}
  =
  \begin{pmatrix}
    \mathcal A_0^I\rho_0\\
    \mathcal A_1^I\rho_1\\
    \mathcal A_2^I\rho_2\\
    \vdots
  \end{pmatrix}
  +
  \begin{pmatrix}
    \mathcal Q_{0,0}&\mathcal Q_{0,1}&&\\
    \mathcal Q_{1,0}&\mathcal Q_{1,1}&\mathcal Q_{1,2}&\\
    &\mathcal Q_{2,1}&\mathcal Q_{2,2}&\ddots\\
    &&\ddots&\ddots
  \end{pmatrix}
  \begin{pmatrix}
    \rho_0\\ \rho_1\\ \rho_2\\ \vdots
  \end{pmatrix},
  \label{eq:interface-operator-fp-system}
\end{equation}
where \(\mathcal A_N^I\) contains
the endpoint transport flux, while \(\mathcal Q\) contains the
interface transitions. The off-diagonal entries of \(\mathcal Q\)
couple only neighboring sectors and its diagonal entries account for
outgoing loss and reflection.

\begin{proposition}[Invariant measure of the auxiliary-variable-mediated process]
\label{prop:invariant-measure-aux}
  Assume that the target \(\widehat\pi\) of
  \eqref{eq:extended-target} is normalizable, the required boundary traces
  exist, and the physical boundary conditions and momentum decay justify
  the integrations by parts. Then the probability measure on
  \(\widehat{\mathsf E}\) defined by
  \begin{equation}
    \Pi^I(dX)
    =\sum_{N=0}^{\infty}\int_{\widehat E_N}
    \delta_{\widehat\iota_N(x)}(dX)\widehat\pi_N(x)\,dx
    \label{eq:componentwise-aux-invariant-measure}
  \end{equation}
  is invariant for the auxiliary-variable-mediated process. Here $\widehat{\iota}_N$ is introduced in \eqref{eq:iota-hat}. Equivalently,
  \(\widehat\pi\) is stationary for \eqref{eq:weak-master-equation}. The
  configuration marginal of \(\Pi^I\) is the grand canonical distribution
  \(\pi\).
\end{proposition}

\begin{proof}
  We give a simplified flux-balance argument here. The detailed interface
  calculation is deferred to Appendix~\ref{app:diffusion}.
  On \(\widehat E_N\), write
  \begin{equation}
    \widehat\pi_N(n,p_n,q^N,p^N)=\bar\pi_N(p_n,q^N,p^N),\qquad
    \bar\pi_N(p_n,q^N,p^N)
    =\pi_N(q^N)\varphi_N(p^N)\varphi_{\mathrm{aux}}(p_n).
    \label{eq:interface-stationary-factorization}
  \end{equation}
  The physical and auxiliary interior operators annihilate their Gibbs
  factors. Hence \(\langle f_N,\mathcal A_N^I\widehat\pi_N\rangle\)
  reduces to the endpoint flux in
  \eqref{eq:interface-transport-traces}. Reflection preserves the Gibbs
  weight, while the local balance identity \eqref{eq:interface-balance},
  the unit Jacobian, and the common normal speed \(1/m_n\) match the
  accepted fluxes across each interface. Thus
  \begin{equation}
    \mathcal B(F,\widehat\pi)
    =-\sum_{N=0}^{\infty}
    \langle f_N,\mathcal A_N^I\widehat\pi_N\rangle.
    \label{eq:interface-stationary-boundary-balance}
  \end{equation}
  The lower endpoint \(n=0\) is covered by mandatory reflection.
  Equation \eqref{eq:weak-master-equation} then proves stationarity of
  \(\Pi^I\). Integrating
  \eqref{eq:extended-target} over \(n,p_n,p^N\) gives \(\pi\).
\end{proof}

\section{Numerical Experiments}
\label{sec:numerics}
We present two numerical experiments to assess the proposed sampling methods.
The first uses a particle-number toy model with no spatial degrees of freedom. This example also
illustrates the systematic bias of CFCMC. The second considers a
three-dimensional Lennard--Jones fluid and compares the results of both
proposed samplers with the equation of state of Johnson et
al.~\cite{johnson1993lennard}.

\subsection{A one-dimensional Gaussian model}
\label{sec:gaussian-model}
In this example, we include the spatial degrees of freedom by considering particles on $\mathbb{R}$ with harmonic confinement and quadratic pair interactions,
\begin{equation}\label{eq:gaussian-energy}
  U_N(q^N)=\frac{\kappa}{2}\sum_{i=1}^N q_i^2
  +\frac{g}{2}\sum_{i<j}(q_i-q_j)^2.
\end{equation}
At inverse temperature $\beta$, the grand canonical distribution is
\begin{equation}\label{eq:gaussian-grand-canonical}
  \pi(q^N,N)=\frac{z^N}{\Xi\,N!}e^{-\beta U_N(q^N)},
\end{equation}
where $z$ is the configurational activity and
$\Xi$ is the normalizing constant. We take $\kappa=1$, $g=2$, $\beta=1$ and
$\zeta=z\sqrt{2\pi/\kappa}=5$. Gaussian integration yields
\begin{equation}\label{eq:gaussian-number-reference}
  p_{\mathrm{phys}}(N)=\frac{1}{\Xi}\frac{\zeta^N}{N!}
  \left(1+\frac{gN}{\kappa}\right)^{-(N-1)/2},
  \qquad N\geq0,
\end{equation}
The reference density for the pooled whole-particle positions is
\begin{equation}\label{eq:gaussian-position-reference}
  \rho_{\mathrm{phys}}(x)=
  \frac{\sum_{N\geq1}N p_{\mathrm{phys}}(N)\phi(x;0,v_N)}
  {\mathbb{E}_{\mathrm{phys}}[N]},
\end{equation}
where $\phi(\cdot;0,v)$ denotes a centered Gaussian density and
$v_N=(\kappa+g)/[\kappa(\kappa+gN)]$.
The reference mean is $\mathbb{E}_{\mathrm{phys}}[N]=1.91888624$. The
reference sum is truncated at $N=28$, with negligible tail error.

Both proposed samplers evolve physical positions and momenta using
underdamped Langevin dynamics discretized by BAOAB, with unit masses
and friction. The auxiliary-variable-mediated sampler uses an Euler--Maruyama
auxiliary noise step and the prescribed interface rule. The jump-mediated
sampler uses a rate-one Poisson clock for equally likely insertion and
deletion proposals, accepted by MH; BAOAB steps are split at proposal
times, and observations are recorded every $0.1$ time units, whether or
not a proposal occurs. Insertion draws positions from
$q_0=\mathcal{N}(0,\kappa^{-1})$ and momenta from $\mathcal{N}(0,1)$.
CFCMC updates positions by Metropolis-corrected HMC (ten leapfrog steps
of size $0.1$). The displayed results use $\Delta t=0.1$ and
$\Delta\lambda=0.05$. Each run discards $2\times10^5$ states and retains
$2\times10^6$; whole-particle positions are collected every 20 states.

\begin{figure}[htbp]
  \centering
  \includegraphics[width=\textwidth]{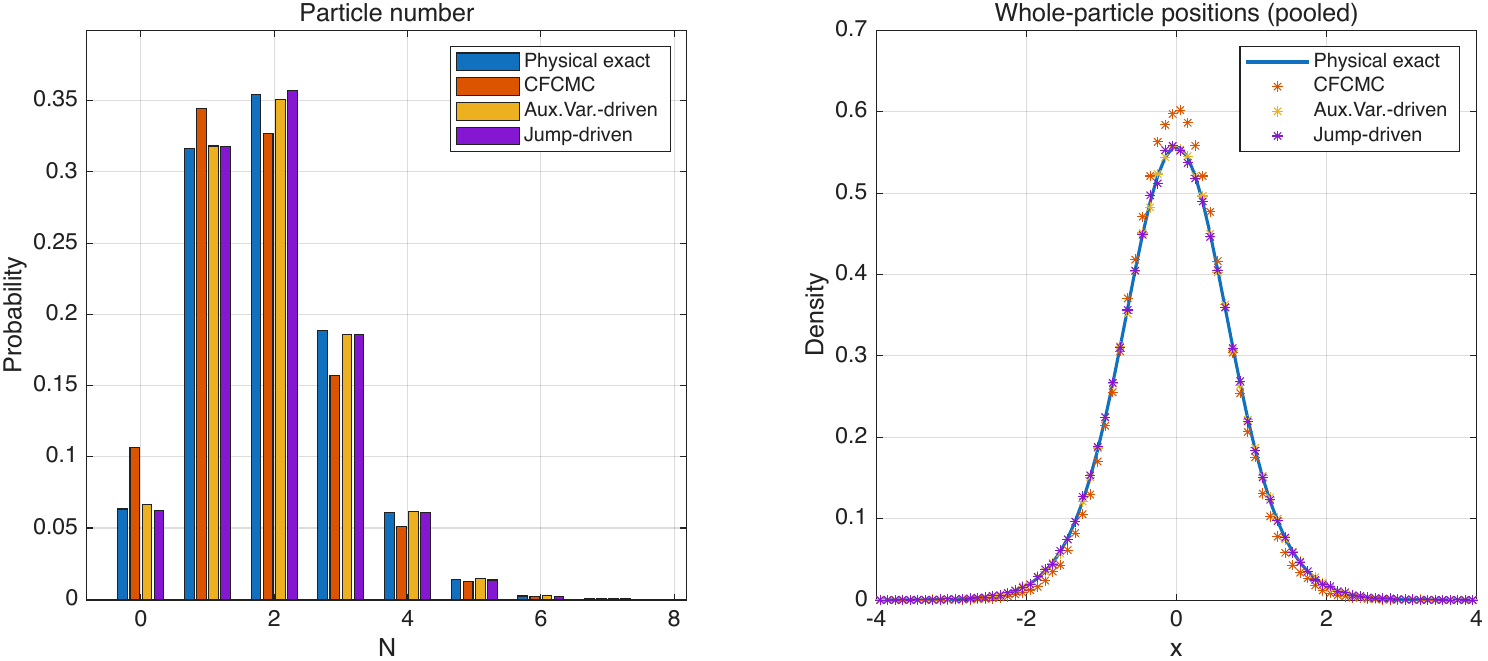}
  \caption{Particle-number distributions (left) and pooled position
    densities (right) for the Gaussian model. Analytical references are
    shown by bars and a solid curve, respectively. CFCMC retains all
  $\lambda$ values.}
  \label{fig:gaussian-model}
\end{figure}

Figure~\ref{fig:gaussian-model} and Table~\ref{tab:gaussian-errors}
show close agreement with both physical marginals for the proposed
samplers, whereas CFCMC underestimates the mean particle
number and gives a more concentrated position density. For empirical
probabilities $\widehat p_i$ and analytical reference probabilities $p_i$,
the total variation distance and Kullback--Leibler divergence are
\begin{equation*}
  \mathrm{TV}(\widehat p,p)=\frac12\sum_i|\widehat p_i-p_i|,
  \qquad
  D_{\mathrm{KL}}(\widehat p\Vert p)
  =\sum_{i:\,\widehat p_i>0}\widehat p_i
  \log\frac{\widehat p_i}{p_i}.
\end{equation*}
The index $i$ labels particle numbers or position histogram bins; $p_i$
is the reference probability mass. Natural
logarithms are used, with zero empirical-mass terms contributing zero
and $D_{\mathrm{KL}}=+\infty$ if $\widehat p_i>0$ but $p_i=0$.
The CFCMC discrepancy reflects its systematic bias. Indeed, the invariant distribution of the CFCMC dynamics is not the grand canonical distribution \eqref{eq:gaussian-grand-canonical}. Instead, a bias is introduce in the potential
\[
U^{CFC}_N(q^N,\lambda)=U_N(q^N)+\lambda\left( \frac{\kappa}{2}q_f^2+\frac{g}{2}\sum_i(q_f-q_i)^2 \right),
\]
where $\lambda$ is the coupling parameter and $q_f$ is the spatial variable of the "fractional particle". Since $\lambda$ does not always equals $0$ or $1$ during the sampling process, the marginal distribution of $(q^N,N)$ is not \eqref{eq:gaussian-grand-canonical}. The numerical result above shows reasonable agreement with this. The bias in the potential results in underestimation of the particle number $N$ and a more concentrated position density.
\begin{table}[htbp]
  \centering
  \caption{Errors against the analytical references. Standard errors
  use 40 consecutive batches; $\mathrm{TV}_x$ uses position histogram bins.}
  \label{tab:gaussian-errors}
  \begin{tabular}{lrrrr}
    \hline
    Sampler & $\langle N\rangle\pm\mathrm{SE}$ & $\mathrm{TV}_N$
    & $D_{\mathrm{KL},N}$ & $\mathrm{TV}_x$ \\
    \hline
    CFCMC (all $\lambda$) & $1.7463\pm0.0337$ & $7.09\times10^{-2}$
    & $1.83\times10^{-2}$ & $3.97\times10^{-2}$ \\
    Auxiliary-variable-mediated & $1.9135\pm0.0060$ & $6.15\times10^{-3}$
    & $1.70\times10^{-4}$ & $4.30\times10^{-3}$ \\
    Jump-mediated & $1.9153\pm0.0076$ & $4.44\times10^{-3}$
    & $6.45\times10^{-5}$ & $5.28\times10^{-3}$ \\
    \hline
  \end{tabular}
\end{table}

\subsection{The Lennard--Jones fluid}
As a more realistic test, we apply the proposed samplers to a
three-dimensional Lennard--Jones fluid in the grand canonical ensemble. In
reduced Lennard--Jones units, the potential energy is
\begin{equation*}
  U(q^N)=\sum_{i<j}\phi(|r_{ij}|),
  \qquad
  \phi(r)=4\left(r^{-12}-r^{-6}\right),
  \qquad
  r_{ij}=q_i-q_j,
\end{equation*}
where $q_i\in\mathbb R^3$ is the position of particle $i$ and
$|r_{ij}|$ is the distance between particles $i$ and $j$.

The particles occupy a cubic box of side length $L$ and volume \(V=L^3\),
with periodic boundary conditions. Including all periodic images gives
\begin{equation*}
  U^*(q^N)
  =\frac{1}{2}\sum_{i=1}^N\sum_{j=1}^N
  \sum_{k\in\mathbb Z^3}^{\prime}
  \phi\bigl(|r_{ij}+kL|\bigr),
\end{equation*}
where the prime excludes the self-interaction term $i=j$, $k=0$.

To accelerate force calculations, we combine kernel splitting with the
random batch method~\cite{jin2022random}. We decompose the Lennard--Jones
potential as
\begin{equation*}
  \phi(r)=\phi_1(r)+\phi_2(r),
\end{equation*}
where
\begin{equation*}
  \phi_1(r)=
  \begin{cases}
    -1, & 0<r<2^{1/6},\\
    4(r^{-12}-r^{-6}), & r\geq 2^{1/6},
  \end{cases}
\end{equation*}
and
\begin{equation*}
  \phi_2(r)=
  \begin{cases}
    4(r^{-12}-r^{-6})+1, & 0<r<2^{1/6},\\
    0, & r\geq 2^{1/6}.
  \end{cases}
\end{equation*}
Here \(\phi_1\) is bounded, whereas \(\phi_2\) contains the
short-range singularity.

We truncate the interaction at a distance $r_c$ and estimate the pressure
using the truncated virial expression with the standard long-range
tail correction:
\begin{equation*}
  \begin{aligned}
    P={}&\frac{\rho}{\beta}
    +\frac{8}{V}\sum_{i=1}^{N}
    \sum_{\substack{j>i\\ r^*_{ij}<r_c}}
    \left[2(r^*_{ij})^{-12}-(r^*_{ij})^{-6}\right]+\frac{16\pi}{3}\rho^2
    \left(\frac{2}{3}r_c^{-9}-r_c^{-3}\right),
  \end{aligned}
\end{equation*}
where $r^*_{ij}$ is the minimum-image distance and
\(\rho=N/V=N/L^3\) is the instantaneous number density.

We consider chemical potentials $\mu=-5,-4,\ldots,5$, with $L=12.6$ and
$T=2$. We set $m=1$ and $\gamma=100$ for both samplers. In the jump-mediated sampler, we set the jump rate $\lambda=200$. In the auxiliary-variable-mediated sampler, we set $m_n=0.002$ and $\gamma_n=0.002$. The continuous variables in both samplers are integrated using the
BAOAB scheme with time step $\Delta t\sim \mathrm{UNIF}[0.0005,0.0015]$. Each proposed state is
obtained by evolving the system for five BAOAB steps. We discard the first
$2\times10^5$ iterations as burn-in and subsequently evaluate the pressure
every ten iterations using the current configuration.

\begin{figure}[htbp]
  \centering
  \includegraphics[width=0.7\textwidth]{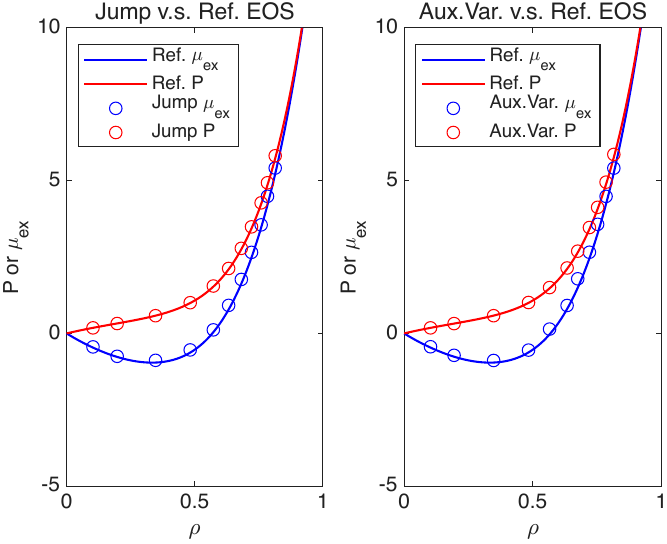}
  \caption{Pressure and excess chemical potential as functions of number
    density for the jump-mediated sampler (left) and the auxiliary-variable-mediated
    sampler (right). Solid curves show the reference equation of state of
    Johnson et al.~\cite{johnson1993lennard}, and circles show the simulation
  results.}
  \label{eos_lj}
\end{figure}

Figure~\ref{eos_lj} compares the simulated pressure and excess chemical
potential with the reference equation of state of Johnson et
al.~\cite{johnson1993lennard}. Both samplers show reasonable agreement with the
reference curves.

\begin{figure}[htbp]
  \centering
  \includegraphics[width=0.75\textwidth]{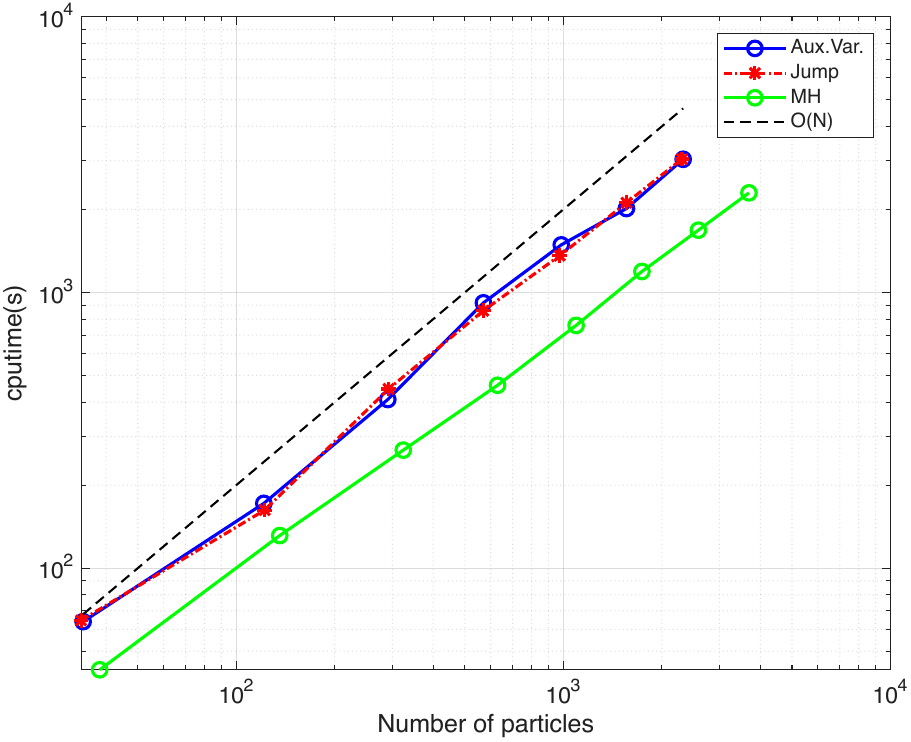}
  \caption{CPU time consumed for $4\times 10^6$ iterations. Plotted against different particle numbers. All three methods exhibit linear scaling.}
  \label{time-scale}
\end{figure}

\begin{figure}[htbp]
  \centering
  \includegraphics[width=0.75\textwidth]{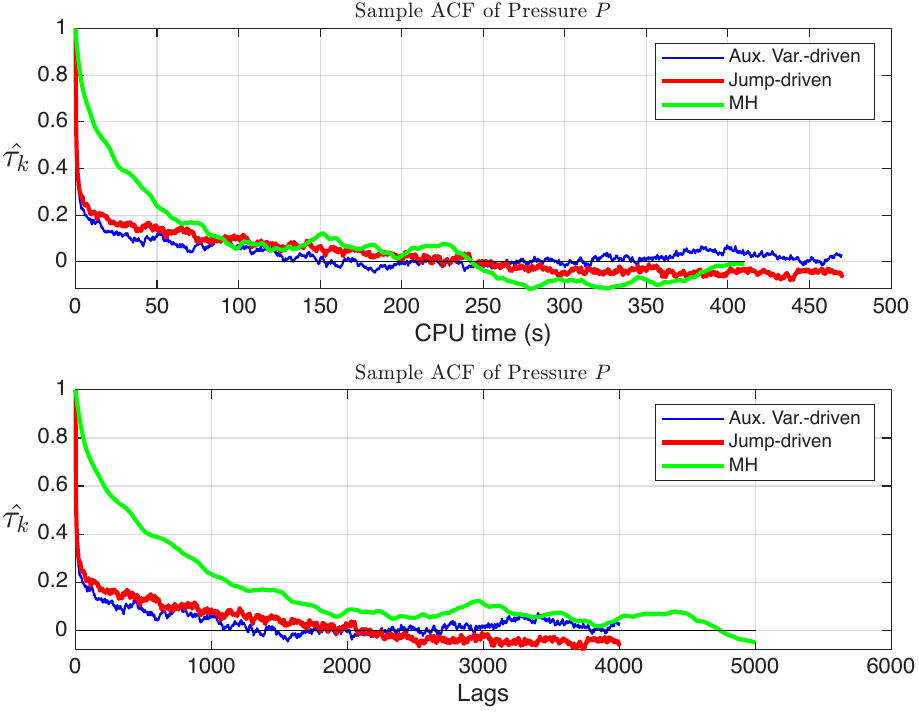}
  \caption{Sample autocorrelation for the auxiliary-variable-mediated,
    jump-mediated, and MH samplers. The ACF is plotted versus CPU time and lags. Both proposed samplers exhibit lower autocorrelation than the MH sampler.}
  \label{acf-time}
\end{figure}

With the random batch method\cite{jin2022random,jin2020random}, both samplers have an $\mathcal{O}(N)$
computational cost per step. Figure~\ref{time-scale} shows the linear
scaling of the computational cost with particle number $N$.
The Metropolis--Hastings (MH) sampler updates one particle at a time and
also has an $\mathcal{O}(N)$ cost per iteration. We compare our algorithm with
the Metropolis-Hastings algorithm in terms of pressure evaluation. Although, as shown in Figure \ref{time-scale}, the MH iterations are faster, Figure~\ref{acf-time} shows that its samples are more strongly correlated than those of the proposed samplers. To compare sampling efficiency, we estimate the effective sample size (ESS) for the pressure observable $P$. Table~\ref{ess} reports the ESS and ESS per minute,
showing that both proposed samplers achieve a higher ESS per minute than
the MH sampler.
\begin{table}[htbp]
    \centering
    \begin{tabular}{c|c|c|c|c}
    \hline
         Method &Total samples &ESS  &ESS per minute &Iteration time (s)\\
         \hline
         Aux.Var&20000 &257 &6.57 &2348 \\
         \hline
         Jump&20000 &214 &5.47 &2350\\
         \hline
         MH&50000 &90 &2.10  &2561\\
         \hline
    \end{tabular}
    \caption{Effective sample sizes for the pressure observable $P$
      using the auxiliary-variable-mediated, jump-mediated, and MH samplers.}
    \label{ess}
\end{table}

\section*{Acknowledgement}

This work was partially supported by the National Key R\&D Program of China, Project Number 2021YFA1002800, and  NSFC 12371400.

\bibliographystyle{plain}
\bibliography{draft}

\clearpage
\appendices

\section{Auxiliary-variable-mediated process}
\label{app:diffusion}
\subsection{Weak adjoint and boundary transition measure}
\label{app:interface-adjoint}

We use the component spaces \(\widehat E_N\), embeddings
\(\widehat\iota_N\), and test families \(F=(f_N)_{N\geq0}\) from
Section~5.2. Put
\[
  \Xi_N=\mathbb R\times\Omega^N\times\mathbb R^{d_N},
  \qquad \xi^N=(p_n,y^N),\qquad y^N=(q^N,p^N),
\]
and let \(d\xi^N=dp_n\,dq^N\,dp^N\). Boundary values of a sector-\(N\)
function at \(n=N\) and \(n=N+1\) are taken from inside \(I_N\).
We assume these traces exist, the physical boundary and momentum terms vanish under
integration by parts, and the total outgoing interface flux is locally
integrable in time.

We first derive the operator $\cA^I_N$ in the forward equation \eqref{eq:interface-forward-operator}. The formal adjoint of \(\mathcal L_N^I\) in the strip interior is
\begin{equation}
\begin{split}
  (\mathcal L_N^I)^*_{\mathrm{int}}\rho_N
  ={}&-\partial_n(v\rho_N)
  +\partial_{p_n}\left(
    \gamma_n v\rho_N
  +\frac{\gamma_n}{\beta}\partial_{p_n}\rho_N\right)
  \\
  &-\nabla_{q^N}\cdot\left(\frac{p^N}{m}\rho_N\right)
  +\nabla_{p^N}\cdot\left[
    \left(\nabla_{q^N}\mathcal U_N
    +\gamma\frac{p^N}{m}\right)\rho_N
  +\frac{\gamma}{\beta}\nabla_{p^N}\rho_N\right],
  \label{eq:appendix-interface-interior-adjoint}
\end{split}
\end{equation}
where \(v(p_n)=\operatorname{sgn}(p_n)/m_n\), and the physical terms are
absent for \(N=0\). Integration by parts in \(n\) therefore gives
\begin{equation}
\begin{split}
  \langle \mathcal L_N^If_N,\mathcal \rho_N\rangle
  ={}&\int_{\widehat E_N}
  f_N(\mathcal L_N^I)^*_{\mathrm{int}}\rho_N\,dx^N\\
  &+\int_{\Xi_N}v(p_n)
  \left[
    f_N((N+1)^-,\xi^N)\rho_N((N+1)^-,\xi^N)
    -f_N(N^+,\xi^N)\rho_N(N^+,\xi^N)
  \right]d\xi^N.\\
  &:=\langle f_N,\cA^I_N\rho_N \rangle
  \label{eq:appendix-interface-adjoint-flux}
\end{split}
\end{equation}
This is the weak adjoint defined in
\eqref{eq:interface-forward-operator}.

We next specify the joint transition measure in
\eqref{eq:interface-jump-expectation}. At the upper face of \(I_N\),
take \(p_n>0\), draw \(z\sim r_N(\cdot\mid y^N)\), and put
\[
  p_+=p_n-m_n\Delta\mathcal H_{N+1}^{+}(y^N,z).
\]
At the lower face of \(I_N\), \(N\geq1\), write
\(y^N=\mathcal I_{N-1}(y^{N-1},z)\), take \(p_n<0\), and put
\[
  p_-=p_n+m_n\Delta\mathcal H_N^{-}(y^{N-1},z).
\]
If the reverse proposal density vanishes at a state of positive target
weight, we take \(\Delta\mathcal H_N^-=+\infty\), so deletion is rejected.

We now proceed to the jump term and introduce the $\Gamma_i$.
\begin{equation}
    \begin{split}
    \mathbb E\!\left[\sum_{0<\tau\leq t}\sum_{i=0}^{\infty}
  \bigl(f_i(x_\tau^i)-f_i(x_{\tau-}^i)\bigr)\right]&={}\mathbb E\!\left[\int_0^t\sum_{i=0}^{\infty}
    \bigl(f_i(x_s^i)-f_i(x_{s-}^i)\bigr)
  \sum_{0<\tau\leq t}\delta(s-\tau)\,ds\right]\\
  &=\sum_{i=0}^{\infty}\!\int_0^t \mathbb E \left[
    \bigl(f_i(x_s^i)-f_i(x_{s-}^i)\bigr)
  \sum_{0<\tau\leq t}\delta(s-\tau)\right]ds
    \end{split}
\end{equation}

We now give the full expression of \(\Gamma_i(ds,dx^i,dx_-^i)\).
This is the expected counting measure of the pre- and post-event states
for interface events affecting component \(i\). The boundary flux of each
pre-event state is distributed among the possible post-event states by the
interface rule.

At the lower boundary \(n=i\), there are three nontrivial possible outcomes for the \(i\)-sector component:
\begin{enumerate}
  \item the process is in the \(i\)-sector before the hit and the deletion move is accepted, so the \(i\)-sector component becomes \(\emptyset_i\);
  \item the process is in the \(i\)-sector before the hit and the deletion move is rejected, so \(p_n\) is reflected;
  \item the process is in the \((i-1)\)-sector before the hit and an insertion move into the \(i\)-sector is accepted.
\end{enumerate}
Denote the $a^{\text{th}}$ to $b^{\text{th}}$ components of $q^i$ and $p^i$ by $q^i|^b_a$ and $p^i|^b_a$.
We have
\begin{equation}
    \begin{split}
        &\Gamma_i^{-}(ds,dx^i,dx^i_-)\\
        &=\frac{1}{m_n}\delta_{(n_- -i)} \delta_{(x^i-\emptyset^i)} \mathbf{1}_{\{p_{n,-}< 0\}} \mathbf{1}_{\{|p_{n,-}|/m_n> \delta\cH^-_{i}\}}\rho_i(x^i_-,s-)dx^idx^i_- ds\\
        &+\frac{1}{m_n} \delta_{(n_- -i)}\delta_{[(n,-p_{n,-},q^i,p^i)-(n_-,p_{n,-},q_-^i,p_-^i)]} \mathbf{1}_{\{p_{n,-}< 0\}} \mathbf{1}_{\{|p_{n,-}|/m_n \leq \delta\cH^-_{i}\}}\rho_i(x^i_-,s-)dx^idx^i_- ds\\
        &+\frac{1}{m_n} \delta_{(n-i)} \delta_{(x^i_--\emptyset^i)} \mathbf{1}_{\{p_n\geq 0\}} \mathbf{1}_{\{|p_n|/m_n \geq- \delta\cH^+_i\}} r\left(q^i|^{d_{i}}_{d_{i-1}},p^i|^{d_{i}}_{d_{i-1}} \big| q^i|^{d_{i-1}}_1,p^i|^{d_{i-1}}_1\right)\\
        &\quad\times \rho_{i-1}\left((i,p_n+m_n\delta \cH^+_i,q^i|^{d_{i-1}}_i,p^i|^{d_{i-1}}_i),s-\right)dx^idx^i_- ds
    \end{split}
    \label{eq:gamma-negative}
\end{equation}
where the three terms correspond precisely to the three possible outcomes listed above. The factor \(1/m_n\) is the magnitude of the normal velocity
of the auxiliary coordinate, since
\(\dot n=\partial_{p_n}K_{\mathrm{aux}}(p_n)
=\operatorname{sgn}(p_n)/m_n\).
Multiplying the one-sided boundary density by the outward normal
speed gives the probability flux per unit time.

Similarly, at the upper boundary $n=i+1$, there are also three nontrivial possible outcomes for the \(i\)-sector component:
\begin{enumerate}
  \item the process is in the \(i\)-sector before the hit and the insertion move is accepted, so the \(i\)-sector component becomes \(\emptyset_i\);
  \item the process is in the \(i\)-sector before the hit and the insertion move is rejected, so \(p_n\) is reflected;
  \item the process is in the \((i+1)\)-sector before the hit and an deletion move into the \(i\)-sector is accepted.
\end{enumerate}
Hence, we have
\begin{equation}
    \begin{split}
        &\Gamma_i^{+}(ds,dx^i,dx^i_-)\\
        &=\frac{1}{m_n} \delta_{(n_- -(i+1))} \delta_{(x^i-\emptyset^i)}\mathbf{1}_{\{p_{n,-}\geq 0\}} \int_{\Omega\times \mathbb{R}^d} \mathbf{1}_{\{|p_{n,-}|/m_n\geq \delta\cH^+_{i}\}}r\left( z \big| q^i_-,p^i_- \right) dz \rho_i(x^i_-,s-)dx^idx^i_- ds\\
        &+\frac{1}{m_n} \delta_{(n_- -(i+1))} \delta_{[(n,-p_{n,-},q^i,p^i)-(n_-,p_{n,-},q_-^i,p_-^i)]} \mathbf{1}_{\{p_{n,-}\geq 0\}}  \\
        &\quad\times \int_{\Omega\times \mathbb{R}^d} \mathbf{1}_{\{|p_{n,-}|/m_n\geq \delta\cH^+_{i}\}}r\left( \qnew,\pnew \big| q^i_-,p^i_- \right) d\qnew d\pnew \rho_i(x^i_-,s-)dx^idx^i_- ds\\
        &+\frac{1}{m_n}\delta(n-(i+1))\delta(x^i_- -\emptyset)\mathbf{1}_{\{p_n<0\}} \int_{\Omega\times \mathbb{R}^d} \mathbf{1}_{\{|p_n|/m_n > - \delta \cH^-_{i+1}\}}\\
        &\quad\times \rho_{i+1}\left(n,p_n-m_n\delta \cH^-_{i+1},(q^i,\qnew),(p^i,\pnew),s-\right) d\qnew d\pnew\ dx^idx^i_- ds
    \end{split}
    \label{eq:gamma-positive}
\end{equation}

For $i=0$, since we have set $\delta\cH^-_0=\infty$, the process is always reflected. Hence, we have
\begin{equation}
    \begin{split}
        &\Gamma_i^{-}(ds,dx^i,dx^i_-)\\
        &=\frac{1}{m_n} \delta_{(n_- -i)}\delta_{[(n,-p_{n,-},q^i,p^i)-(n_-,p_{n,-},q_-^i,p_-^i)]} \mathbf{1}_{\{p_{n,-}< 0\}}  \rho_i(x^i_-,s-)dx^idx^i_- ds\\
    \end{split}
    \label{eq:gamma-negative-zero}
\end{equation}
Combining \eqref{eq:gamma-negative} and \eqref{eq:gamma-positive} we arrive at the full expression of $\Gamma_i$:
\begin{equation}
    \Gamma_i(ds,dx^i,dx^i_-)=\Gamma_i^{+}(ds,dx^i,dx^i_-)+\Gamma_i^{-}(ds,dx^i,dx^i_-)
\end{equation}

Expanding \(\int_0^t\mathcal B_s(F,\rho)\,ds.\) in \eqref{eq:interface-jump-expectation} gives the entries of \(\mathcal Q\) in \eqref{eq:coupled-master-equation}.
We suppress the common time argument \(s\) in the boundary densities in following expressions.
The Dirac factors below act on the boundary values of component \(N\):
\[
  \begin{aligned}
    \langle f_N,\delta(n-N)g\rangle
    &=\int_{\Xi_N}f_N(N^+,\xi^N)g(\xi^N)\,d\xi^N,\\
    \langle f_N,\delta(n-(N+1))g\rangle
    &=\int_{\Xi_N}f_N((N+1)^-,\xi^N)g(\xi^N)\,d\xi^N.
  \end{aligned}
\]
Thus the following formulas specify boundary measures in the same weak
sense as \(\mathcal A_N^I\).

For insertion into sector \(N\geq1\), write
\(y^N=\mathcal I_{N-1}(y^{N-1},z)\) and abbreviate
\(\Delta\mathcal H_N^+=\Delta\mathcal H_N^+(y^{N-1},z)\).
An arrival momentum \(p_n>0\) corresponds to the pre-hit momentum
\(p_n+m_n\Delta\mathcal H_N^+>0\). Since the append map and this
momentum shift have unit absolute Jacobian, the insertion operator is
\begin{align}
  \mathcal Q_{N,N-1}\rho_{N-1}
  ={}&\frac{\delta(n-N)}{m_n}
    \mathbf1_{\{p_n>0\}}
    \mathbf1_{\{p_n+m_n\Delta\mathcal H_N^+>0\}}\notag\\
  &\quad{}\times r_{N-1}(z\mid y^{N-1})\,
    \rho_{N-1}^+(p_n+m_n\Delta\mathcal H_N^+,y^{N-1}).
  \label{eq:appendix-q-insertion}
\end{align}
Here \(z\) is determined by the arrival state \(y^N\), so there is no
remaining proposal integral.

For deletion into sector \(N\geq0\), put
\(\Delta\mathcal H_{N+1}^+=\Delta\mathcal H_{N+1}^+(y^N,z)\).
The pre-hit momentum in sector \(N+1\) is
\(p_n+m_n\Delta\mathcal H_{N+1}^+<0\). Integrating out the removed
particle gives
\begin{align}
  \mathcal Q_{N,N+1}\rho_{N+1}
  ={}&\frac{\delta(n-(N+1))}{m_n}\mathbf1_{\{p_n<0\}}
    \int
      \mathbf1_{\{p_n+m_n\Delta\mathcal H_{N+1}^+<0\}}\notag\\
  &\qquad{}\times
      \rho_{N+1}^-(p_n+m_n\Delta\mathcal H_{N+1}^+,
                          \mathcal I_N(y^N,z))\,dz.
  \label{eq:appendix-q-deletion}
\end{align}
There is no proposal factor in this operator, since deletion removes
the last particle deterministically.

The diagonal operator combines reflection gains with the loss of the
pre-hit state at every outgoing event. For \(N\geq1\), it is
\begin{align}
  \mathcal Q_{N,N}\rho_N
  ={}&\frac{\delta(n-N)}{m_n}
    \Bigl[
      \mathbf1_{\{p_n>0\}}
      \mathbf1_{\{p_n+m_n\Delta\mathcal H_N^+\leq0\}}
      \rho_N^-(-p_n,y^N)
      -\mathbf1_{\{p_n<0\}}\rho_N^-(p_n,y^N)
    \Bigr]\notag\\
  &+\frac{\delta(n-(N+1))}{m_n}
    \Bigl[
      \mathbf1_{\{p_n<0\}}\rho_N^+(-p_n,y^N)
      \int r_N(z\mid y^N)
        \mathbf1_{\{p_n+m_n\Delta\mathcal H_{N+1}^+\geq0\}}\,dz
      \notag\\
  &\hspace{48mm}
      -\mathbf1_{\{p_n>0\}}\rho_N^+(p_n,y^N)
    \Bigr].
  \label{eq:appendix-q-diagonal}
\end{align}
The gain terms use the reflected pre-hit momentum \(-p_n\).
The loss terms include both accepted and rejected events, since the
pre-hit state contributes \(-f_N\) to either jump increment.
At \(N=0\), the lower-endpoint contribution is instead
\begin{equation}
  \frac{\delta(n)}{m_n}
    \Bigl[
      \mathbf1_{\{p_n>0\}}\rho_0^-(-p_n,y^0)
      -\mathbf1_{\{p_n<0\}}\rho_0^-(p_n,y^0)
    \Bigr],
  \label{eq:appendix-q-zero-reflection}
\end{equation}
while the upper-endpoint contribution in
\eqref{eq:appendix-q-diagonal} remains valid.
Equations~\eqref{eq:appendix-q-insertion}--\eqref{eq:appendix-q-zero-reflection}
therefore specify all entries of the interface operator.

\subsection{Cancellation of the stationary boundary terms}
\label{app:interface-cancellation}

We now substitute the target \(\widehat\pi\) into the component operators
of Appendix~\ref{app:interface-adjoint}. As in
\eqref{eq:interface-stationary-factorization}, its
restriction to each strip is independent of \(n\), with
\[
  \bar\pi_N(p_n,y^N)
  =\frac{1}{ZZ_{\mathrm{aux}}}
  \exp\!\left[-\beta\left(\mathcal G_N(y^N)
  +\frac{|p_n|}{m_n}\right)\right].
\]
Note that both boundary traces of \(\widehat\pi_N\) equal \(\bar\pi_N\), and
\(\bar\pi_N(-p_n,y^N)=\bar\pi_N(p_n,y^N)\).

\paragraph{Interior contribution.}
The Gibbs factors satisfy
\[
  \partial_{p_n}\bar\pi_N=-\beta v(p_n)\bar\pi_N,\qquad
  \nabla_{p^N}\bar\pi_N=-\beta\frac{p^N}{m}\bar\pi_N,\qquad
  \nabla_{q^N}\bar\pi_N
  =-\beta\nabla_{q^N}\mathcal U_N\,\bar\pi_N.
\]
The first identity is understood weakly at \(p_n=0\).
Substitution gives \((\mathcal L_N^I)^*_{\mathrm{int}}\widehat\pi_N=0\).
Using the boundary Dirac convention of Appendix~\ref{app:interface-adjoint},
\eqref{eq:appendix-interface-adjoint-flux} therefore becomes
\begin{equation}
  \mathcal A_N^I\widehat\pi_N
  =v(p_n)\bar\pi_N
    \bigl[\delta(n-(N+1))-\delta(n-N)\bigr].
  \label{eq:appendix-stationary-interior-flux}
\end{equation}
These endpoint terms need not vanish individually.

To compare the terms at each endpoint, write
\[
  \mathcal Q_{N,N}
  =\mathcal Q_{N,N}^{-}+\mathcal Q_{N,N}^{+},
\]
where the superscripts denote the lower and upper endpoint
contributions in \eqref{eq:appendix-q-diagonal}.
We have following cancellation relations:
\begin{itemize}
  \item \textbf{Lower endpoint \(n=N\), \(N\geq1\).}
    Write \(y^N=\mathcal I_{N-1}(y^{N-1},z)\), with
    \(\Delta\mathcal H_N^+=\Delta\mathcal H_N^+(y^{N-1},z)\).
    On the accepted insertion branch,
    \(p_n>0\) and \(p_n+m_n\Delta\mathcal H_N^+>0\), so
    \eqref{eq:interface-balance} gives
    \begin{equation}
      r_{N-1}(z\mid y^{N-1})\,
      \bar\pi_{N-1}(p_n+m_n\Delta\mathcal H_N^+,y^{N-1})
      =\bar\pi_N(p_n,y^N).
      \label{eq:appendix-lower-accepted-weight}
    \end{equation}
    Substituting this identity and the evenness of \(\bar\pi_N\) into
    \eqref{eq:appendix-q-insertion} and \eqref{eq:appendix-q-diagonal}
    yields
    \begin{align}
      \mathcal Q_{N,N-1}\widehat\pi_{N-1}
      &=
      \frac{\delta(n-N)}{m_n}\bar\pi_N
      \mathbf1_{\{p_n>0\}}
      \mathbf1_{\{p_n+m_n\Delta\mathcal H_N^+>0\}},\notag\\
      \mathcal Q_{N,N}^{-}\widehat\pi_N
      &=
      \frac{\delta(n-N)}{m_n}\bar\pi_N
      \left[
        \mathbf1_{\{p_n>0\}}
        \mathbf1_{\{p_n+m_n\Delta\mathcal H_N^+\leq0\}}
        -\mathbf1_{\{p_n<0\}}
      \right].
      \label{eq:appendix-q-lower-stationary}
    \end{align}
    The two gain indicators are complementary. Adding the operators
    therefore gives
    \begin{align}
      \mathcal Q_{N,N-1}\widehat\pi_{N-1}
      +\mathcal Q_{N,N}^{-}\widehat\pi_N
      &=
      \frac{\delta(n-N)}{m_n}\bar\pi_N
      \left[\mathbf1_{\{p_n>0\}}-\mathbf1_{\{p_n<0\}}\right]\notag\\
      &=\delta(n-N)v(p_n)\bar\pi_N,
      \label{eq:appendix-lower-flux-cancellation}
    \end{align}
    which cancels the lower-endpoint term of
    \(\mathcal A_N^I\widehat\pi_N\) in
    \eqref{eq:appendix-stationary-interior-flux}.

  \item \textbf{Upper endpoint \(n=N+1\).}
    Set \(\Delta\mathcal H_{N+1}^+
    =\Delta\mathcal H_{N+1}^+(y^N,z)\).
    On the accepted deletion branch, \(p_n<0\) and
    \(p_n+m_n\Delta\mathcal H_{N+1}^+<0\). The reverse weight identity is
    \begin{equation}
      \bar\pi_{N+1}(p_n+m_n\Delta\mathcal H_{N+1}^+,
                          \mathcal I_N(y^N,z))
      =r_N(z\mid y^N)\bar\pi_N(p_n,y^N).
      \label{eq:appendix-upper-accepted-weight}
    \end{equation}
    Equations~\eqref{eq:appendix-q-deletion} and
    \eqref{eq:appendix-q-diagonal} consequently become
    \begin{align}
      \mathcal Q_{N,N+1}\widehat\pi_{N+1}
      &=
      \frac{\delta(n-(N+1))}{m_n}\bar\pi_N
      \mathbf1_{\{p_n<0\}}
      \int r_N(z\mid y^N)
        \mathbf1_{\{p_n+m_n\Delta\mathcal H_{N+1}^+<0\}}\,dz,\notag\\
      \mathcal Q_{N,N}^{+}\widehat\pi_N
      &=
      \frac{\delta(n-(N+1))}{m_n}\bar\pi_N
      \left[
        \mathbf1_{\{p_n<0\}}
        \int r_N(z\mid y^N)
          \mathbf1_{\{p_n+m_n\Delta\mathcal H_{N+1}^+\geq0\}}\,dz
        -\mathbf1_{\{p_n>0\}}
      \right].
      \label{eq:appendix-q-upper-stationary}
    \end{align}
    The complementary indicators and the normalization of \(r_N\)
    give
    \begin{align}
      \mathcal Q_{N,N+1}\widehat\pi_{N+1}
      +\mathcal Q_{N,N}^{+}\widehat\pi_N
      &=
      \frac{\delta(n-(N+1))}{m_n}\bar\pi_N
      \left[\mathbf1_{\{p_n<0\}}-\mathbf1_{\{p_n>0\}}\right]\notag\\
      &=-\delta(n-(N+1))v(p_n)\bar\pi_N,
      \label{eq:appendix-upper-flux-cancellation}
    \end{align}
    cancelling the upper-endpoint term in
    \eqref{eq:appendix-stationary-interior-flux}.

  \item \textbf{Reflection at \(n=0\).}
    Substituting the even density \(\bar\pi_0\) into
    \eqref{eq:appendix-q-zero-reflection} gives
    \begin{align}
      \mathcal Q_{0,0}^{-}\widehat\pi_0
      &=
      \frac{\delta(n)}{m_n}
      \left[
        \mathbf1_{\{p_n>0\}}\bar\pi_0(-p_n,y^0)
        -\mathbf1_{\{p_n<0\}}\bar\pi_0(p_n,y^0)
      \right]\notag\\
      &=\delta(n)v(p_n)\bar\pi_0.
      \label{eq:appendix-zero-flux-cancellation}
    \end{align}
    This cancels the lower-endpoint term of
    \(\mathcal A_0^I\widehat\pi_0\); the upper-endpoint calculation is
    unchanged.
\end{itemize}

Combining the endpoint identities with
\eqref{eq:appendix-stationary-interior-flux} yields
\begin{equation}
  \mathcal A_N^I\widehat\pi_N
  +\mathcal Q_{N,N-1}\widehat\pi_{N-1}
  +\mathcal Q_{N,N}\widehat\pi_N
  +\mathcal Q_{N,N+1}\widehat\pi_{N+1}=0,
  \qquad N\geq0,
  \label{eq:appendix-component-stationarity}
\end{equation}
in the weak sense, with the \(N-1\) term omitted for \(N=0\).
Summing against a test family recovers
\eqref{eq:interface-stationary-boundary-balance} and completes the
stationarity calculation in Proposition \ref{prop:invariant-measure-aux}.

\section{Jump-mediated process}
\label{app:jump}
\subsection{Component operators}
\label{app:jump-operators}

We use the component spaces, operators and the append--remove proposals and symmetric rate \(\lambda\) of Section~\ref{subsec:jump-process}.
Write \(y^N=(q^N,p^N)\), and suppress the common time argument of the
densities. The first subscript of \(\mathcal Q^J_{N,M}\) denotes the
destination sector.

The gain operators follow from the transported-measure definition
\eqref{eq:jump-gain-operator}. For insertion into sector \(N\geq1\),
write \(y^N=\mathcal I_{N-1}(y^{N-1},z)\). The append map has unit
absolute Jacobian, so
\begin{equation}
  (\mathcal Q^J_{N,N-1}\rho_{N-1})(y^N)
  =\lambda\,\rho_{N-1}(y^{N-1})
    r_{N-1}(z\mid y^{N-1})
    \alpha_{N-1}^+(y^{N-1},z).
  \label{eq:appendix-jump-insertion-operator}
\end{equation}
Here \(y^{N-1}\) and \(z\) are determined by the arrival state \(y^N\).
For deletion from sector \(N+1\), all states
\(\mathcal I_N(y^N,z)\) can produce the same arrival state \(y^N\).
Integrating over the removed particle gives
\begin{equation}
  (\mathcal Q^J_{N,N+1}\rho_{N+1})(y^N)
  =\lambda\int
    \rho_{N+1}(\mathcal I_N(y^N,z))
    \alpha_{N+1}^-(\mathcal I_N(y^N,z))\,dz,
  \qquad N\geq0.
  \label{eq:appendix-jump-deletion-operator}
\end{equation}
These formulas describe densities of the transported measures, even
though the conditional proposal kernels
\eqref{eq:insertion-proposal-kernel}--\eqref{eq:deletion-proposal-kernel}
may be singular.

Since a rejected proposal leaves the state unchanged, only accepted proposals contribute to the loss operator. With the
convention \(\alpha_0^-=0\), its expression for all \(N\geq0\) is
\begin{equation}
  (\mathcal Q^J_{N,N}\rho_N)(y^N)
  =-\lambda\,\rho_N(y^N)
    \left[
      \alpha_N^-(y^N)
      +\int r_N(z\mid y^N)\alpha_N^+(y^N,z)\,dz
    \right].
  \label{eq:appendix-jump-diagonal-operator}
\end{equation}
All \(z\)-integrals are over \(\Omega\times\mathbb R^d\),
and \(\mathcal Q^J_{N,M}=0\) for \(|N-M|>1\). At \(N=0\), the
insertion gain and the deletion loss are absent.

\subsection{Cancellation of the stationary terms}
\label{app:jump-cancellation}

We substitute \(\pi'\) from \eqref{eq:jump-dist} into these operators.
Its Gibbs factors satisfy
\[
  \nabla_{q^N}\pi'_N
    =-\beta\nabla_{q^N}\mathcal U_N\,\pi'_N,\qquad
  \nabla_{p^N}\pi'_N=-\beta\frac{p^N}{m}\pi'_N.
\]
In \eqref{eq:jump-interior-forward-generator}, the Hamiltonian terms
cancel each other, as do friction and diffusion. Under the boundary
and decay assumptions of Proposition~1, this gives
\begin{equation}
  \mathcal A_N^J\pi'_N=0,\qquad N\geq0,
  \label{eq:appendix-jump-interior-stationarity}
\end{equation}
where \(\mathcal A_0^J=0\) by definition.

For the jump terms, the acceptance probabilities
\eqref{eq:jump-insertion-acceptance}--\eqref{eq:jump-deletion-acceptance}
give the pointwise identity
\begin{align}
  \pi'_N(y^N)r_N(z\mid y^N)\alpha_N^+(y^N,z)
  &=
    \min\!\left\{\pi'_N(y^N)r_N(z\mid y^N),
                 \pi'_{N+1}(\mathcal I_N(y^N,z))\right\}\notag\\
  &=
    \pi'_{N+1}(\mathcal I_N(y^N,z))
    \alpha_{N+1}^-(\mathcal I_N(y^N,z)).
  \label{eq:appendix-jump-pointwise-balance}
\end{align}
Write
\(\mathcal Q^J_{N,N}
 =\mathcal Q^{J,-}_{N,N}+\mathcal Q^{J,+}_{N,N}\),
where the two terms denote the deletion and insertion losses,
respectively, in \eqref{eq:appendix-jump-diagonal-operator}.
We have following cancellation relations:
\nopagebreak[4]
\begin{itemize}
  \item \textbf{Exchange with sector \(N-1\), \(N\geq1\).}
    For \(y^N=\mathcal I_{N-1}(y^{N-1},z)\), substitute
    \eqref{eq:appendix-jump-pointwise-balance} with index \(N-1\)
    into \eqref{eq:appendix-jump-insertion-operator}. This gives
    \begin{align}
      (\mathcal Q^J_{N,N-1}\pi'_{N-1})(y^N)
      &=\lambda\,\pi'_{N-1}(y^{N-1})
        r_{N-1}(z\mid y^{N-1})
        \alpha_{N-1}^+(y^{N-1},z)\notag\\
      &=\lambda\,\pi'_N(y^N)\alpha_N^-(y^N)
       =-(\mathcal Q^{J,-}_{N,N}\pi'_N)(y^N).
      \label{eq:appendix-jump-lower-cancellation}
    \end{align}
    Thus insertion from \(N-1\) cancels the deletion loss from \(N\).

  \item \textbf{Exchange with sector \(N+1\).}
    Substitution into \eqref{eq:appendix-jump-deletion-operator} yields
    \begin{align}
      (\mathcal Q^J_{N,N+1}\pi'_{N+1})(y^N)
      &=\lambda\int
        \pi'_{N+1}(\mathcal I_N(y^N,z))
        \alpha_{N+1}^-(\mathcal I_N(y^N,z))\,dz\notag\\
      &=\lambda\,\pi'_N(y^N)
        \int r_N(z\mid y^N)\alpha_N^+(y^N,z)\,dz\notag\\
      &=-(\mathcal Q^{J,+}_{N,N}\pi'_N)(y^N).
      \label{eq:appendix-jump-upper-cancellation}
    \end{align}
    Hence deletion from \(N+1\) cancels the insertion loss from \(N\).
    This calculation also covers \(N=0\), where
    \(\mathcal Q^{J,-}_{0,0}=0\).
\end{itemize}

Combining the two jump cancellations with
\eqref{eq:appendix-jump-interior-stationarity} gives
\begin{equation}
  \mathcal A_N^J\pi'_N
  +\mathcal Q^J_{N,N-1}\pi'_{N-1}
  +\mathcal Q^J_{N,N}\pi'_N
  +\mathcal Q^J_{N,N+1}\pi'_{N+1}=0,
  \qquad N\geq0,
  \label{eq:appendix-jump-component-stationarity}
\end{equation}
with the \(N-1\) term omitted for \(N=0\). This proves stationarity
in \eqref{eq:jump-fpe-component}, or equivalently in the measure form
\eqref{eq:jump-measure-master-equation}, and completes the calculation
in Proposition \ref{prop:invariant-measure-jump}.

\end{document}